\documentclass[pdflatex,sn-nature]{sn-jnl}
\setcitestyle{numbers,square,comma,sort&compress}
\hypersetup{hidelinks}

\usepackage{graphicx}%
\usepackage{multirow}%
\usepackage{amsmath,amssymb,amsfonts}%
\usepackage{amsthm}%
\usepackage{xcolor}%
\usepackage{textcomp}%
\usepackage{manyfoot}%
\usepackage{booktabs}%
\usepackage{algorithm}%
\usepackage{algorithmicx}%
\usepackage{algpseudocode}%
\usepackage{listings}%

\usepackage{diagbox}
\usepackage{array}
\usepackage{longtable}
\usepackage{paralist}
\usepackage{cleveref}
\usepackage[most]{tcolorbox}
\usepackage{tabularx}
\usepackage{makecell}
\usepackage{enumitem}
\usepackage{setspace}
\usepackage[utf8]{inputenc}
\usepackage[T1]{fontenc}

\theoremstyle{thmstyleone}%
\theoremstyle{thmstyletwo}%

\theoremstyle{thmstylethree}%

\begin{document}

\title[ARM-RSPA]{ARM-RSPA: Augmented Reality Meeting with Real-Time Summarization and Playback Assistant}


\author[1]{\fnm{Yu-Hsiang} \sur{Chen}}\email{r12922148@csie.ntu.edu.tw}

\author[1]{\fnm{Xing-You} \sur{Chen}}\email{antonychen5ds2@gmail.com}

\author[1]{\fnm{Hsing-Yuan} \sur{Wang}}\email{sindistant@gmail.com}

\author[1]{\fnm{Ting-Hao} \sur{Chiu}}\email{howard50515@gmail.com}

\author[1]{\fnm{Robin} \sur{Fischer}}\email{d08922027@csie.ntu.edu.tw}

\author*[1]{\fnm{Li-Chen} \sur{Fu}}\email{lichen@ntu.edu.tw}

\affil[1]{\orgdiv{Computer Science and Information Engineering}, \orgname{National Taiwan University}, \orgaddress{\street{Roosevelt Road}, \city{Taipei}, \postcode{106319}, \country{Taiwan}}}


\abstract{
Augmented Reality (AR) meetings enable immersive collaboration but impose high cognitive load because speech, visual context, and 3D spatial interactions are transient and difficult to review. This work investigates whether real-time summarization combined with spatial playback can improve understanding in synchronous AR collaboration. We propose ARM-RSPA, an AR meeting system that integrates Whisper, CLIP, LLaVA-Next, retrieval-augmented generation, and an application-specific multi-agent orchestration pipeline. The system synchronizes user-specific views, records interaction events, retrieves relevant meeting segments from user queries, and reconstructs 3D object manipulations for contextual playback. A controlled user study ($N=11$) compared ARM-RSPA with traditional video meetings and AR-only meetings. ARM-RSPA significantly improved information recall ($p < 0.05$) and usability while reducing cognitive load measured through the NASA Task Load Index (NASA-TLX). The results show that integrating multimodal summarization with spatial playback can mitigate the split-attention effect in AR meetings and provide an effective external memory mechanism for reviewing collaborative 3D interactions.
}




\maketitle



\section{Introduction}

With the announcement of the development of Orion Glasses\cite{RN120} by Meta, Extended Reality (XR) technology advances are now within reach. XR—an umbrella term encompassing Augmented Reality (AR), Virtual Reality (VR), and Mixed Reality (MR)—can be utilized in various domains such as education, work, and entertainment, enhancing convenience in daily life. Since the pandemic, remote meetings have become ubiquitous. Through XR technology, remote meetings can further improve functionality and immersion. Compared to traditional flat video conferencing platforms like Google Meet~\cite{RN138} and Microsoft Teams~\cite{RN139}, XR meetings provide virtual 3D spaces that offer users the freedom to interact with each other and manipulate virtual objects. XR meetings, such as those described in~\cite{RN143}, possess spatial advantages that traditional 2D video meetings simply cannot offer.

During meetings, participants often find it difficult to keep pace with the speaker. Missing an explanation can hinder comprehension of subsequent content, forcing attendees either to interrupt mid-presentation or to wait until a pause to ask questions. To aid understanding and retention, various tools—such as transcripts, meeting notes, and recordings—are typically used. In online meetings, video or audio recordings can be processed with speech-to-text or automatic speech recognition (ASR) models to produce transcriptions, while large language models (LLMs) like GPT-4~\cite{RN141} can summarize key points.

However, in XR meetings, information is not conveyed solely through speech; it is intrinsically linked to spatial interactions—such as pointing, rotating objects, or navigating a 3D environment. Recent work in mobile AR has demonstrated the importance of precise spatial perception for effective user interaction~\cite{becker2025synergizing}. Traditional transcription and text-based summarization approaches cannot effectively capture these spatial dimensions. Furthermore, while screen recording can capture visual data, it lacks semantic structure, making it difficult to index or query specific interaction events. Existing research on real-time summarization within XR meetings often focuses on text or static visuals, leaving the integration of spatial playback with semantic summarization underexplored.

To address these gaps, we propose \textbf{ARM-RSPA}, a system architecture that integrates State-of-the-Art (SOTA) multimodal models to capture both meeting content and the surrounding virtual environment. Based on user queries, ARM-RSPA generates query-relevant summaries and orchestrates the replay of key interactions within the XR environment.

Our primary contributions are summarized as follows:
\begin{itemize}
    \item \textbf{System Integration of Multimodal Models:} We present a novel integration of SOTA foundational models (Whisper, CLIP, LLaVA-Next) within an AR framework. Rather than optimizing individual components, we focus on the architectural orchestration required to fuse audio, visual, and spatial data for real-time assistance.
    \item \textbf{Application-Specific Multi-Agent Orchestration:} We propose a multi-agent architecture specifically adapted for the constraints of synchronous AR meetings. Unlike general-purpose agent frameworks, our system is optimized to handle real-time spatial synchronization and user-specific view rendering.
    \item \textbf{System Validation:} We demonstrate the efficacy of our system through a controlled user study. Results indicate statistically significant improvements in information recall and usability compared to traditional methods, validating the architectural design.
\end{itemize}

\section{Related Work}\label{sec:related_work}

We survey related literature and compare our system with existing works to highlight our architectural distinctions. We select systems with concepts similar to our research as targets for comparison~\cite{RN131, RN91, RN133, RN110}. The specific comparison is shown in \Cref{tab:comparison}.

\subsection{Integration of Foundation Models}
Our work focuses on the system-level integration of established foundation models rather than component-level algorithm development. We utilize OpenAI Whisper~\cite{RN107} for ASR due to its demonstrated robustness across diverse acoustic environments compared to traditional models like Kaldi or DeepSpeech. Similarly, we leverage CLIP~\cite{RN108} for visual-semantic alignment, relying on its proven zero-shot capabilities. By building upon these SOTA components, ARM-RSPA ensures high-fidelity input processing, allowing our evaluation to focus on the efficacy of the \textit{interaction design} and \textit{system architecture}.

\subsection{Livestream and Meeting Assistants}
This category refers to system designs that use Large Language Models (LLM) to help summarize content. CatchLive~\cite{RN91} uses bots to summarize streaming video segments; VideoLLM-Online~\cite{RN133} helps users understand situations based on real-time images. Since U Been Gone~\cite{RN110} focuses on supporting users after they leave VR meetings.
While recent research has begun to explore LLMs in XR~\cite{RN_R3_1, RN_R3_2, RN_R3_3}, most existing solutions focus on textual or static visual summaries. Our work differentiates itself by integrating 3D spatial playback—allowing users to re-experience the \textit{motion} and \textit{interaction} of objects, which is critical for spatial understanding.

\subsection{Multi-user System and Orchestration}
Both ElectroVR~\cite{RN131} and Since U Been Gone~\cite{RN110} are VR collaborative systems supporting multiple users. General-purpose multi-agent frameworks like AutoGen or LangChain provide robust structures for asynchronous text-based tasks. However, synchronous AR meetings require handling continuous streams of spatial coordinates (3+3 DOF) and ensuring low-latency state synchronization across clients. ARM-RSPA adapts the multi-agent paradigm specifically for these synchronous spatial constraints, assigning dedicated agents to handle the unique visual perspective of each participant.

\subsection{Comparisons and Baselines}
Evaluating AR meeting assistants requires appropriate baselines. While text-based GPT summarizers are powerful, they are inherently limited to semantic information and cannot capture or replay spatial interactions (e.g., "How did the speaker rotate the engine model?"). Comparing a spatial AR system with a text-only tool would result in an invalid comparison. Therefore, we validate ARM-RSPA against Video Meetings (the current industry standard) and AR-only Meetings to isolate the specific contribution of the intelligent assistant.

\begin{table}[ht]
\caption{Comparison of related systems}
\hspace*{-0.5cm}
\centering
\begin{tabular}{|l|cccc|}
\hline
\textbf{Method} &
\makecell{\textbf{Livestream} \\ \textbf{Summarization}} &
\makecell{\textbf{Multi-user} \\ \textbf{System}} &
\makecell{\textbf{XR} \\ \textbf{Interactions}} &
\textbf{Playback} \\
\hline
ElectroVR~\cite{RN131}  & & \checkmark & \checkmark & \checkmark \\
Catchlive~\cite{RN91}  & \checkmark & \checkmark & & \\
VideoLLM-Online~\cite{RN133} & \checkmark & &  & \\
Since U Been Gone~\cite{RN110} & \checkmark & \checkmark & \checkmark & \\
\textbf{Ours} & \checkmark & \checkmark &  \checkmark & \checkmark \\
\hline
\end{tabular}
\label{tab:comparison}
\end{table}

\section{System Components}\label{sec:component}

\begin{figure}[!ht]
    \centering
    \includegraphics[width=\linewidth]{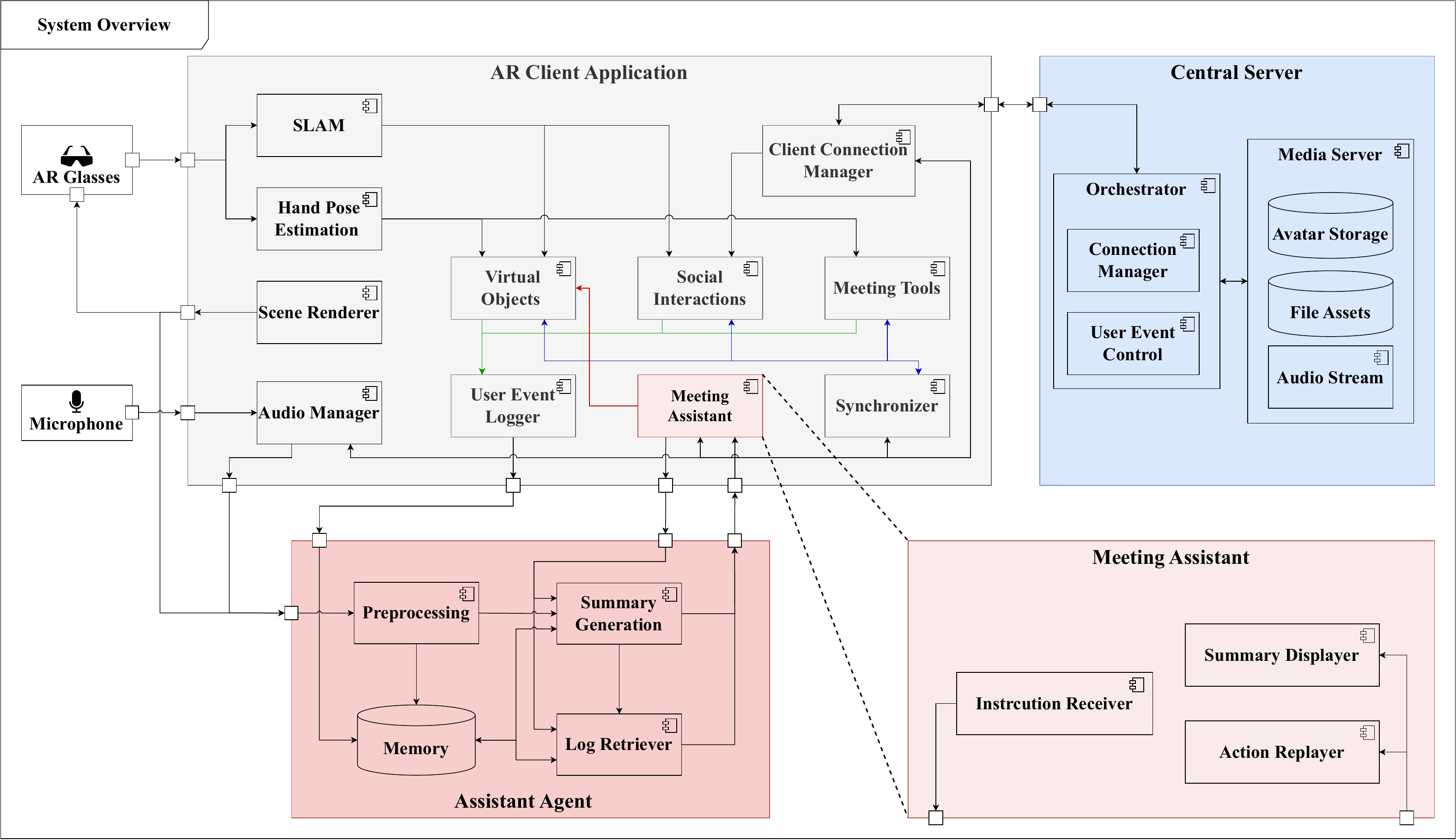}
    \caption[System Component Graph]{The full component graph of the system. The system comprises three main components: the Client Application (grey), the Central Server (blue), and the Assistant Framework (red).}
    \label{fig:system_component_graph}
\end{figure}

ARM-RSPA consists of three main components: Client Application, Assistant, and Central Server. \Cref{sec:app} (Client Application) presents the application's use cases and design objectives. \Cref{sec:assistant_framework} (Assistant) provides an in-depth analysis of the system's assistant module. \Cref{sec:server} (Central Server) explains the communication framework. \Cref{fig:system_component_graph} illustrates the component dependencies. Notably, the system is designed with a device-agnostic architecture; while our validation utilizes specific hardware (Jorjin J-Reality), the client-server communication and AI processing pipeline are compatible with standard Unity-based XR platforms.

\begin{figure}[!ht]
    \centering
    \includegraphics[width=0.75\linewidth]{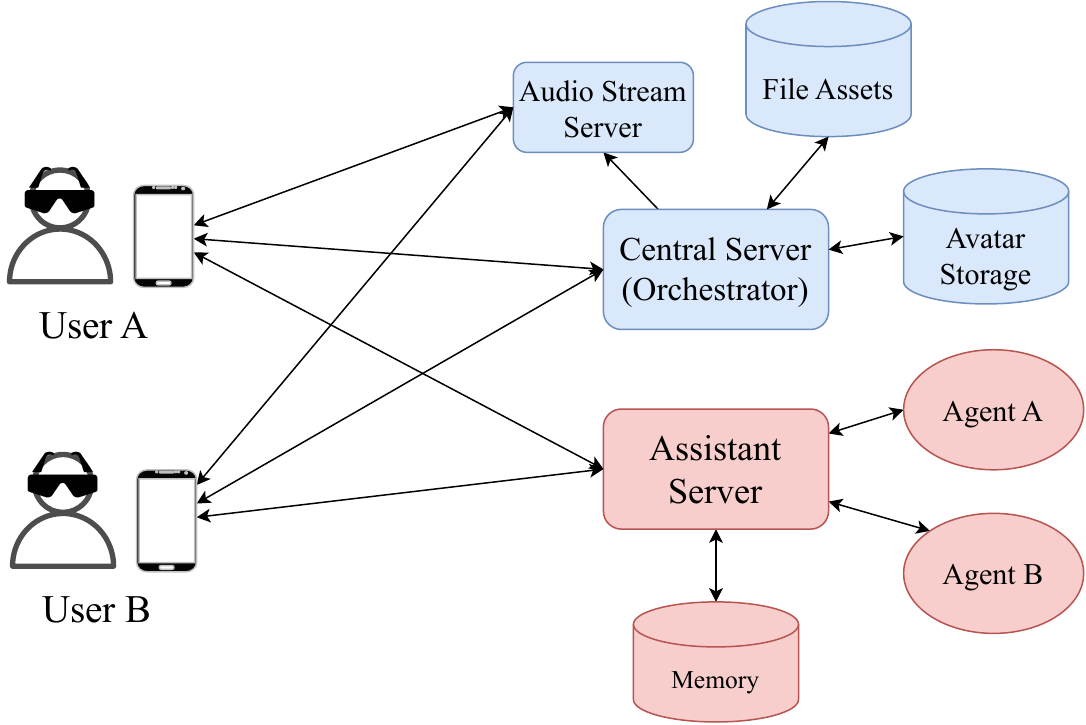}
    \caption[Network Structure]{The network structure of the system. Multiple clients connect to the central server for synchronization and to the assistant server for summarization and playback.}
    \label{fig:network_structure}
\end{figure}

\clearpage


\section{Application Design}\label{sec:app}

We introduce the client application development, focusing on how user interactions are designed to generate the structured data necessary for the intelligent assistant.

\subsection{User Interface and Object Manipulation}
\begin{figure}[htbp]
    \centering
    \begin{tabular}{cc}
    \includegraphics[width=0.45\linewidth]{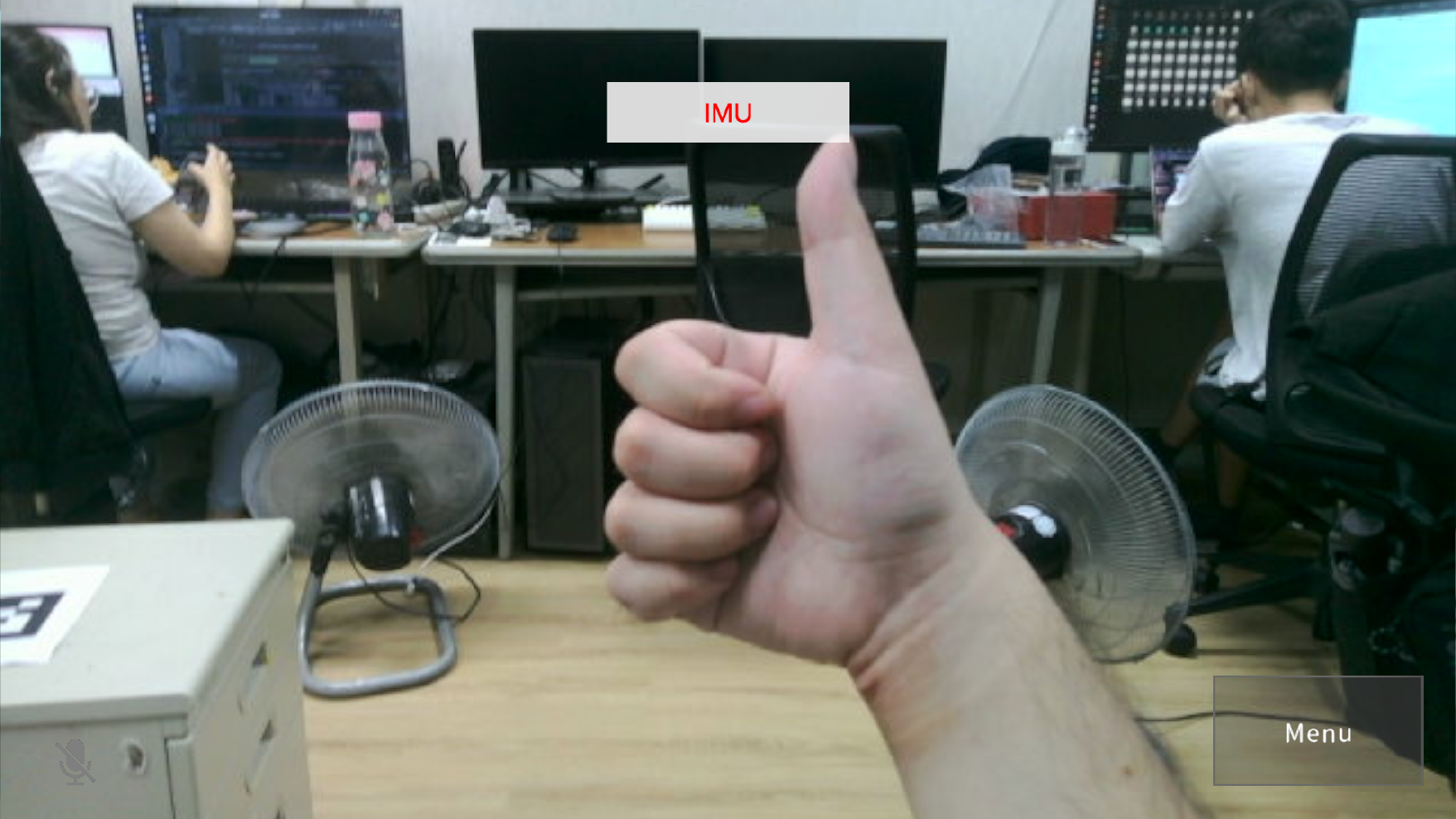} &
    \includegraphics[width=0.45\linewidth]{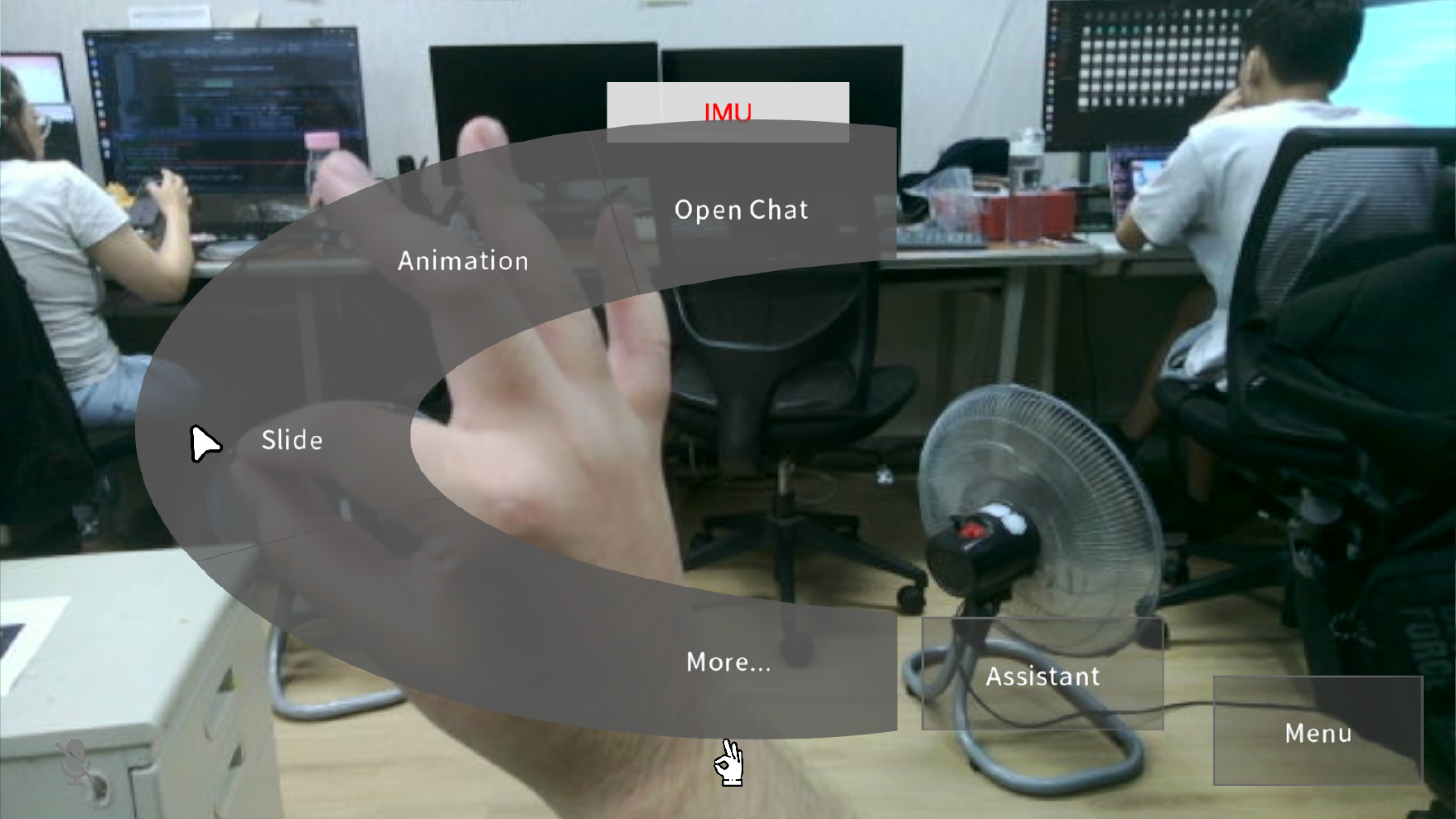} \\
    (a) & (b)
    \end{tabular}
    \caption[UI Demonstration]{(a) Radial menu activation via gesture. (b) Cursor-based selection.}
    \label{fig:UI}
\end{figure}

\begin{figure}[!htp]
    \centering
    \begin{tabular}{cc}
    \includegraphics[width=0.45\linewidth]{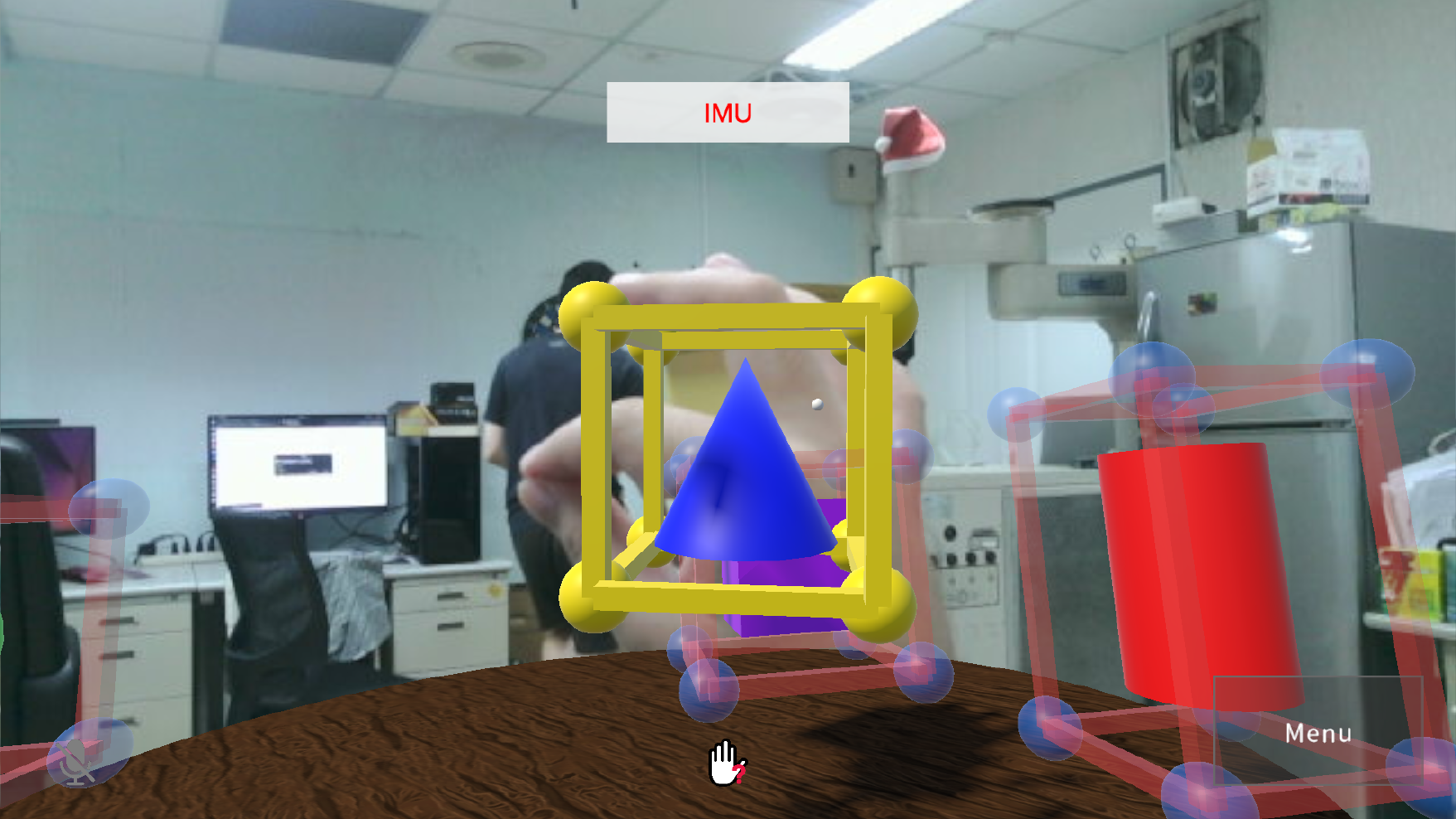} &
    \includegraphics[width=0.45\linewidth]{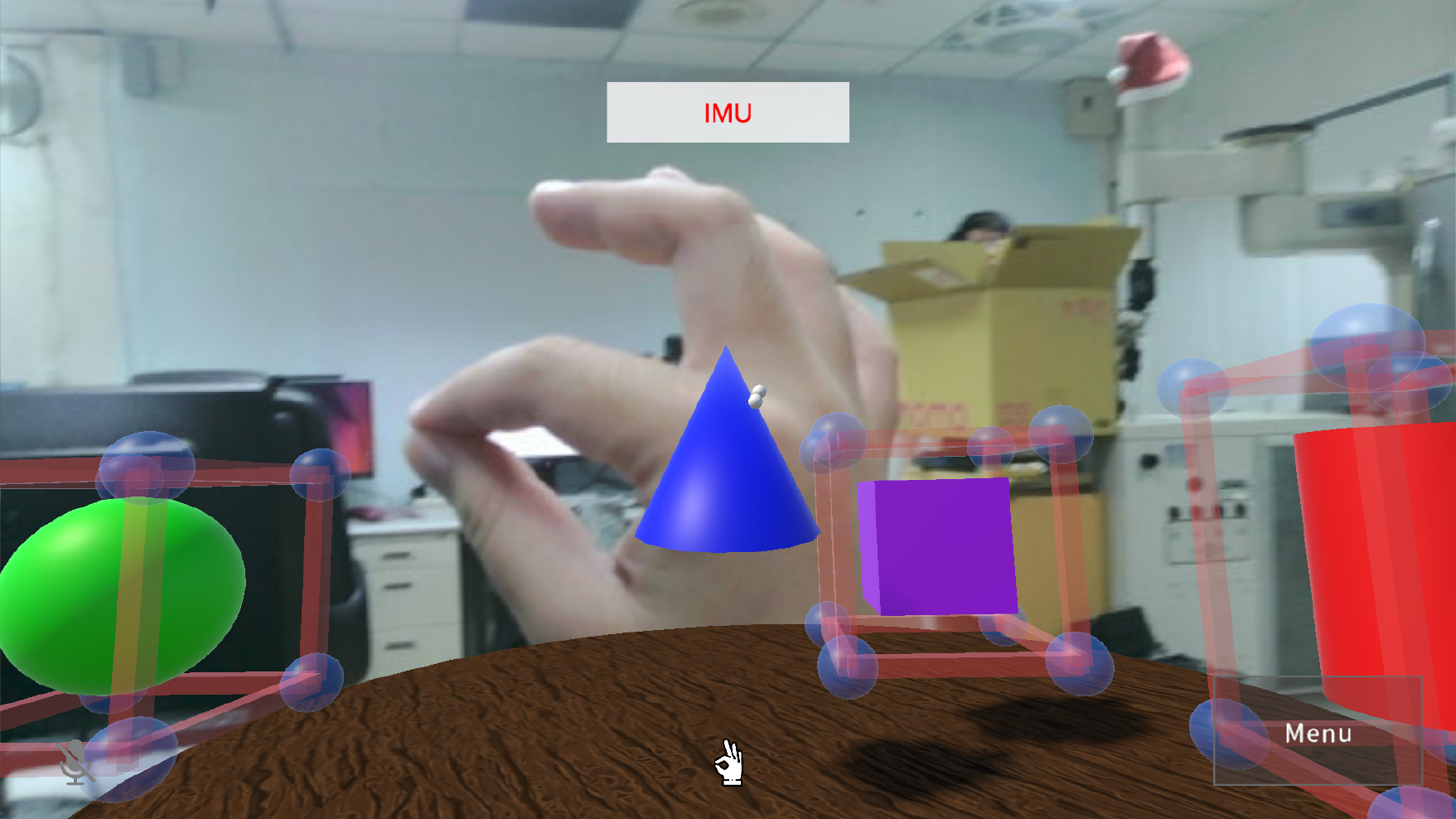} \\
    (a) & (b)
    \end{tabular}
    \caption[Translation Demonstration]{Visual cues for object translation.}
    \label{fig:translation}
\end{figure}

\begin{figure}[!htp]
    \centering
    \begin{tabular}{cc}
    \includegraphics[width=0.45\linewidth]{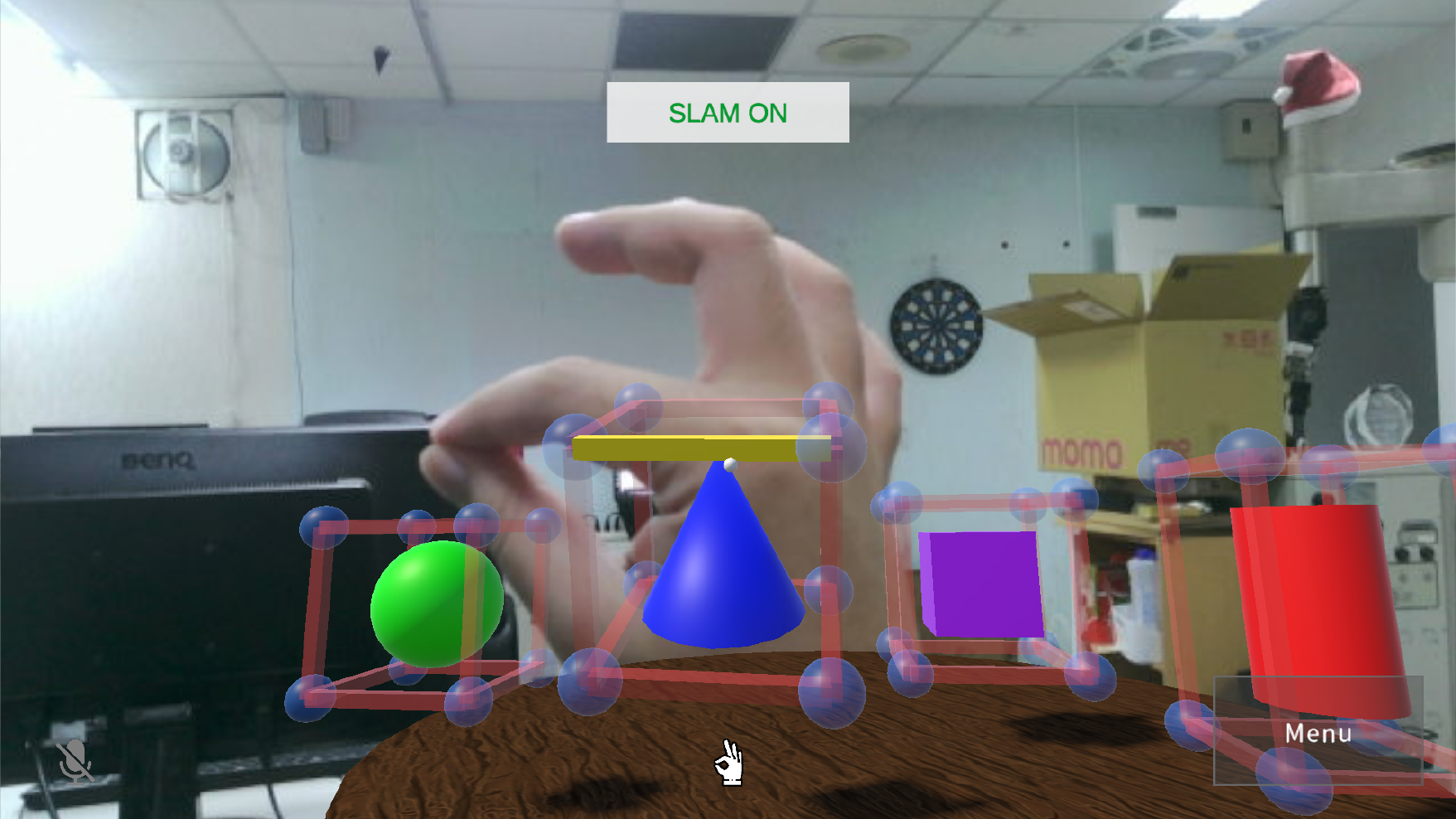} &
    \includegraphics[width=0.45\linewidth]{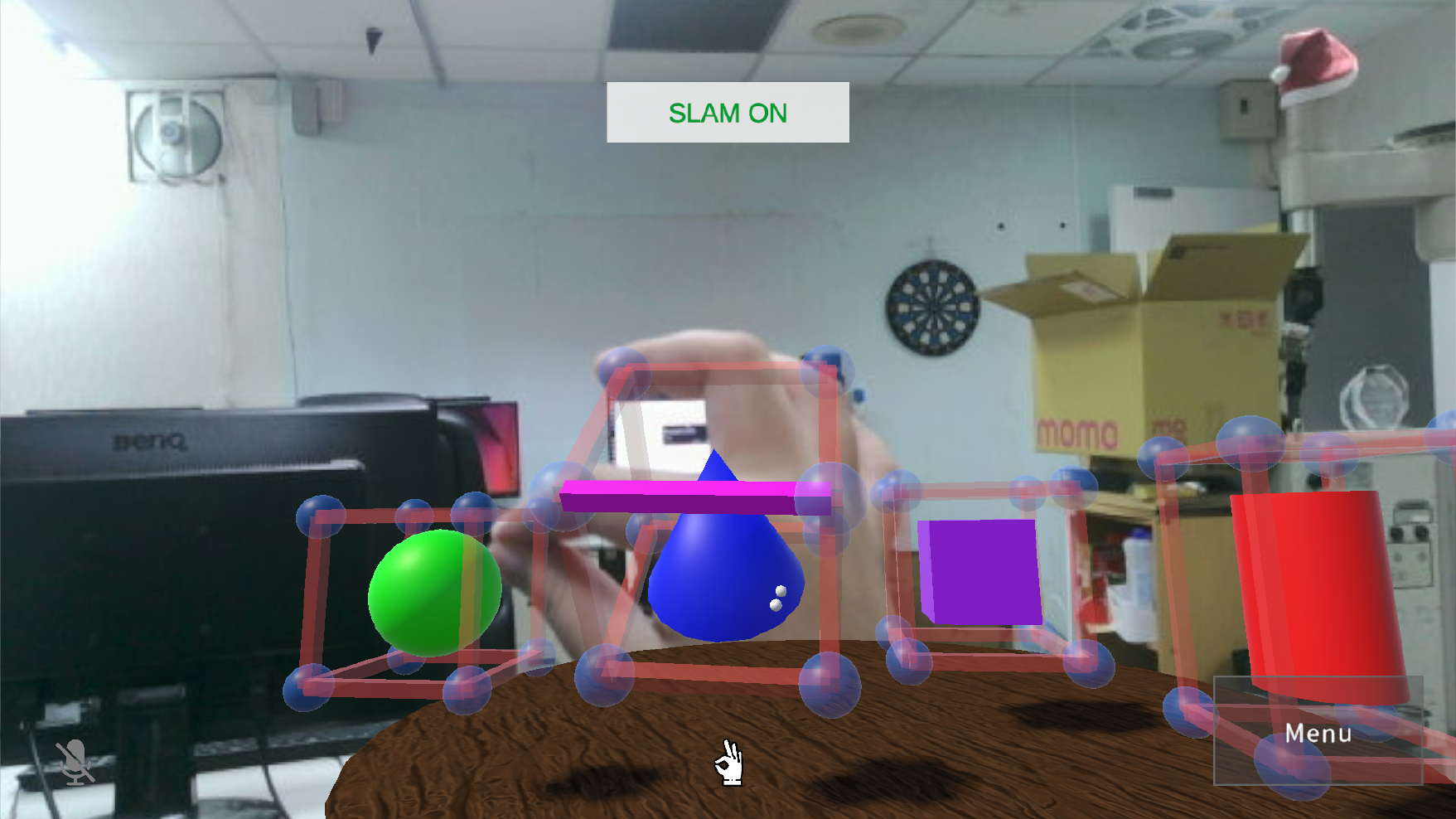} \\
    (a) & (b)
    \end{tabular}
    \caption[Rotation Demonstration]{Visual cues for object rotation.}
    \label{fig:rotation}
\end{figure}

\begin{figure}[!htp]
    \centering
    \begin{tabular}{cc}
    \includegraphics[width=0.45\linewidth]{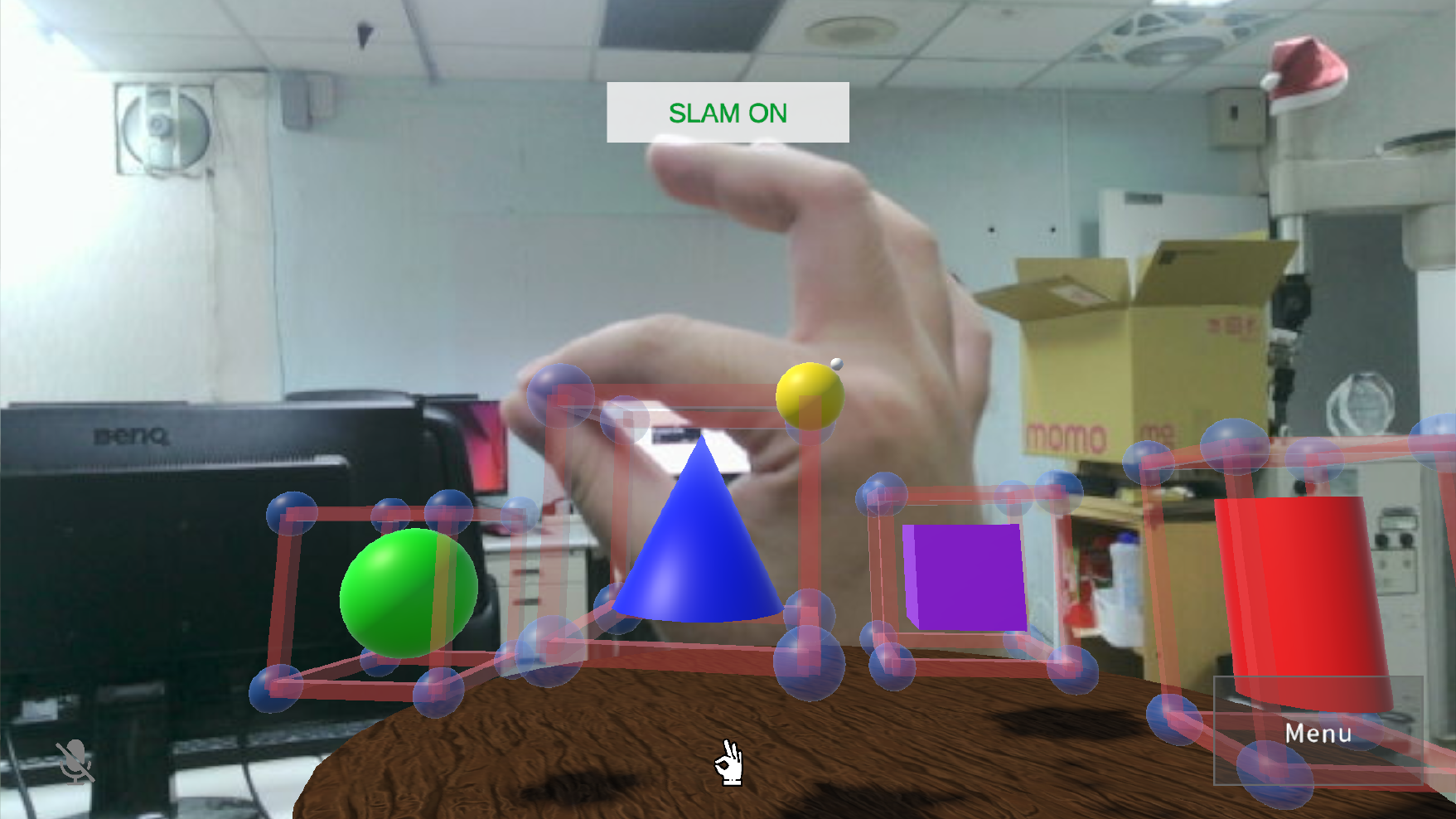} &
    \includegraphics[width=0.45\linewidth]{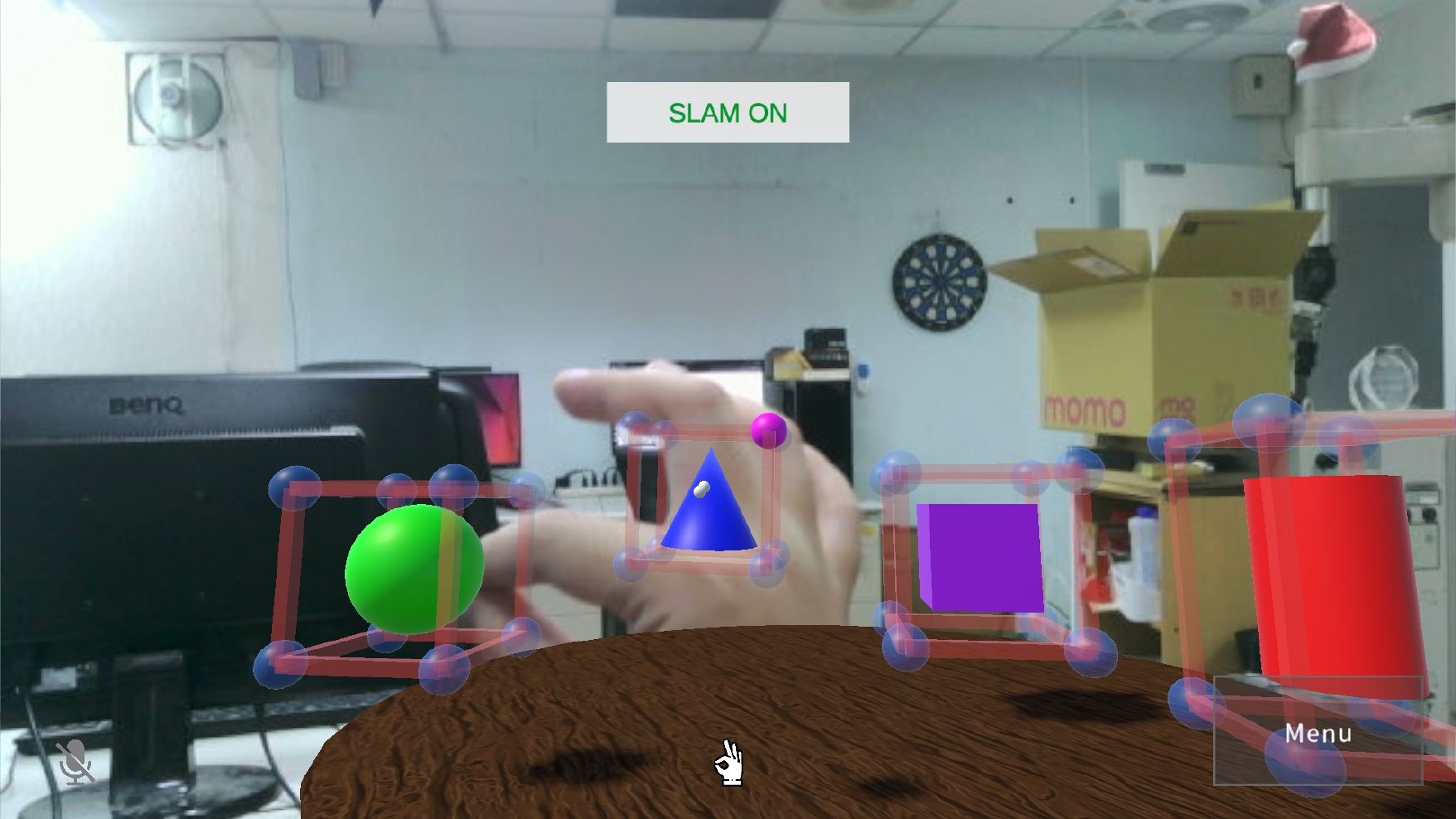} \\
    (a) & (b)
    \end{tabular}
    \caption[Scaling Demonstration]{Visual cues for object scaling.}
    \label{fig:scaling}
\end{figure}

The system employs a gesture-based interaction model powered by Mediapipe 3D hand pose estimation. Recognizing complex dynamic gestures remains a core challenge in vision-based interfaces~\cite{nayan2024multimodal}. To ensure intuitive control, we implement a 3+3 DOF (Degree of Freedom) manipulation system. Users can select interface elements via a radial menu triggered by specific gestures (\Cref{fig:UI}). For 3D objects, a bounding box metaphor enables translation, rotation, and scaling (\Crefrange{fig:translation}{fig:scaling}).

\subsection{Meeting Tools}
\begin{figure}[!htp]
  \centering
  \begin{tabular}{cc}
    \includegraphics[width=0.45\linewidth]{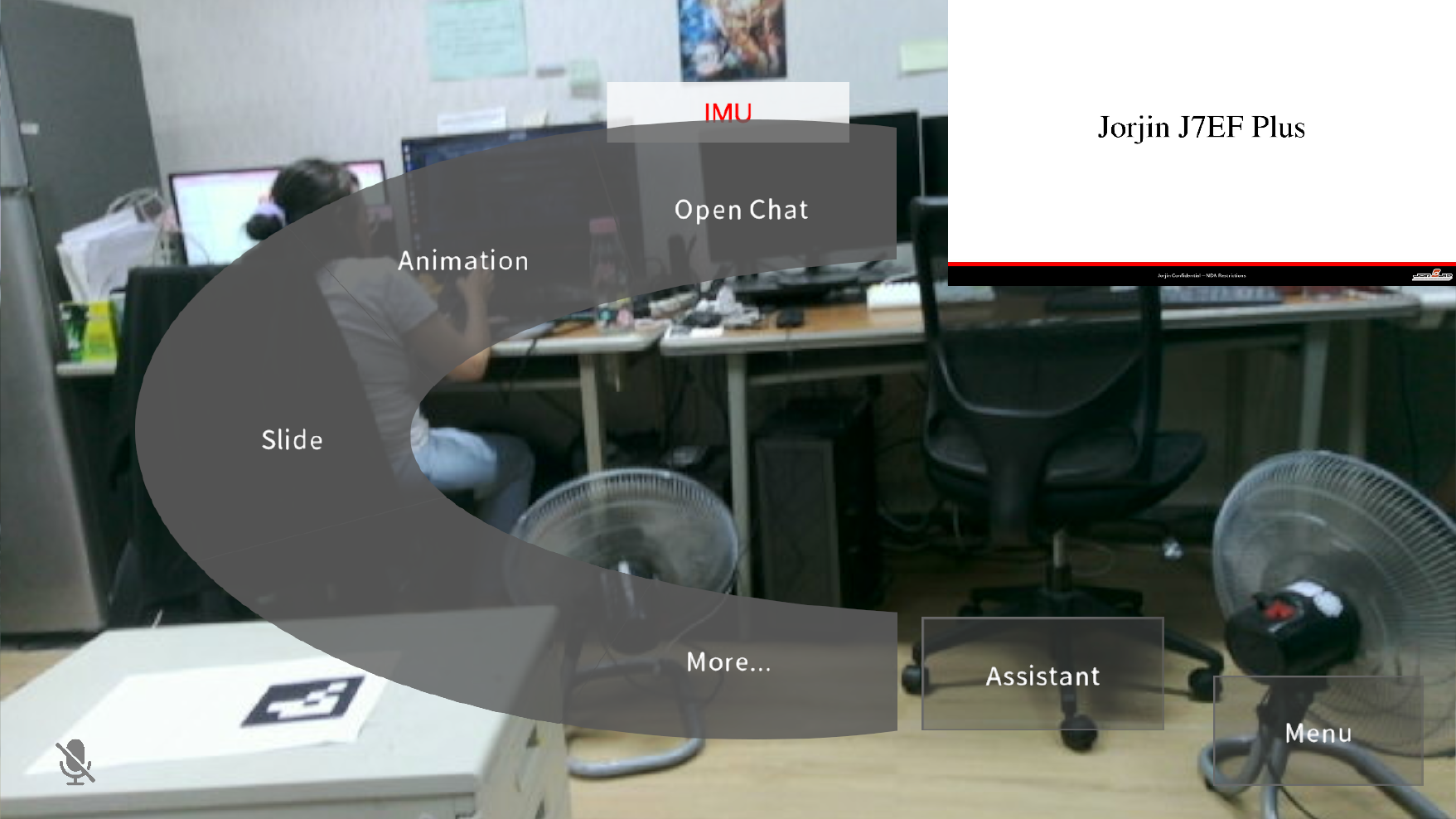} &
    \includegraphics[width=0.45\linewidth]{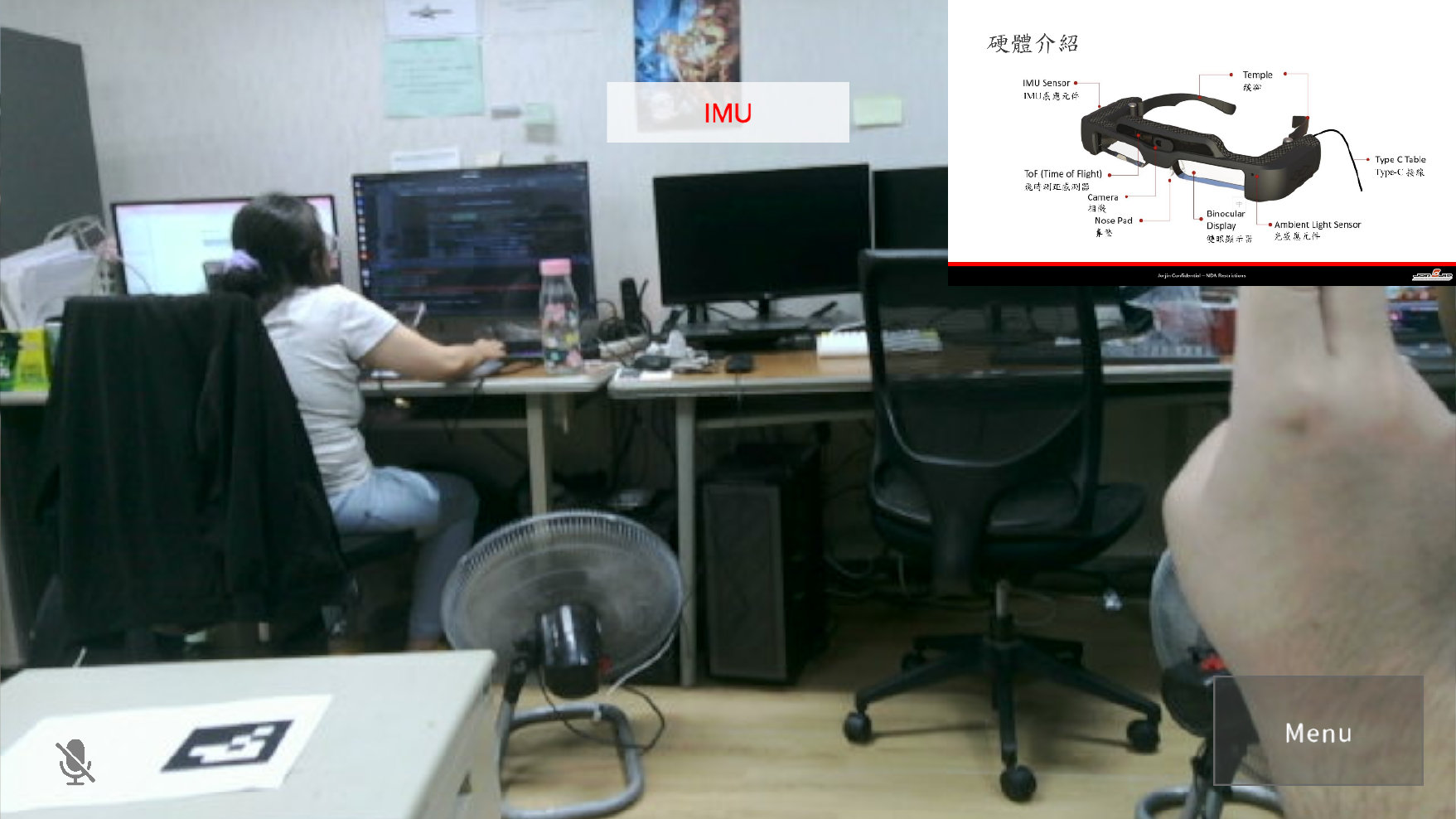} \\
    (a) & (b)
  \end{tabular}
  \caption[Slide Demonstration]{Slide navigation interface.}
  \label{fig:slides}
\end{figure}

\begin{figure}[!htp]
  \centering
  \begin{tabular}{cc}
    \includegraphics[width=0.45\linewidth]{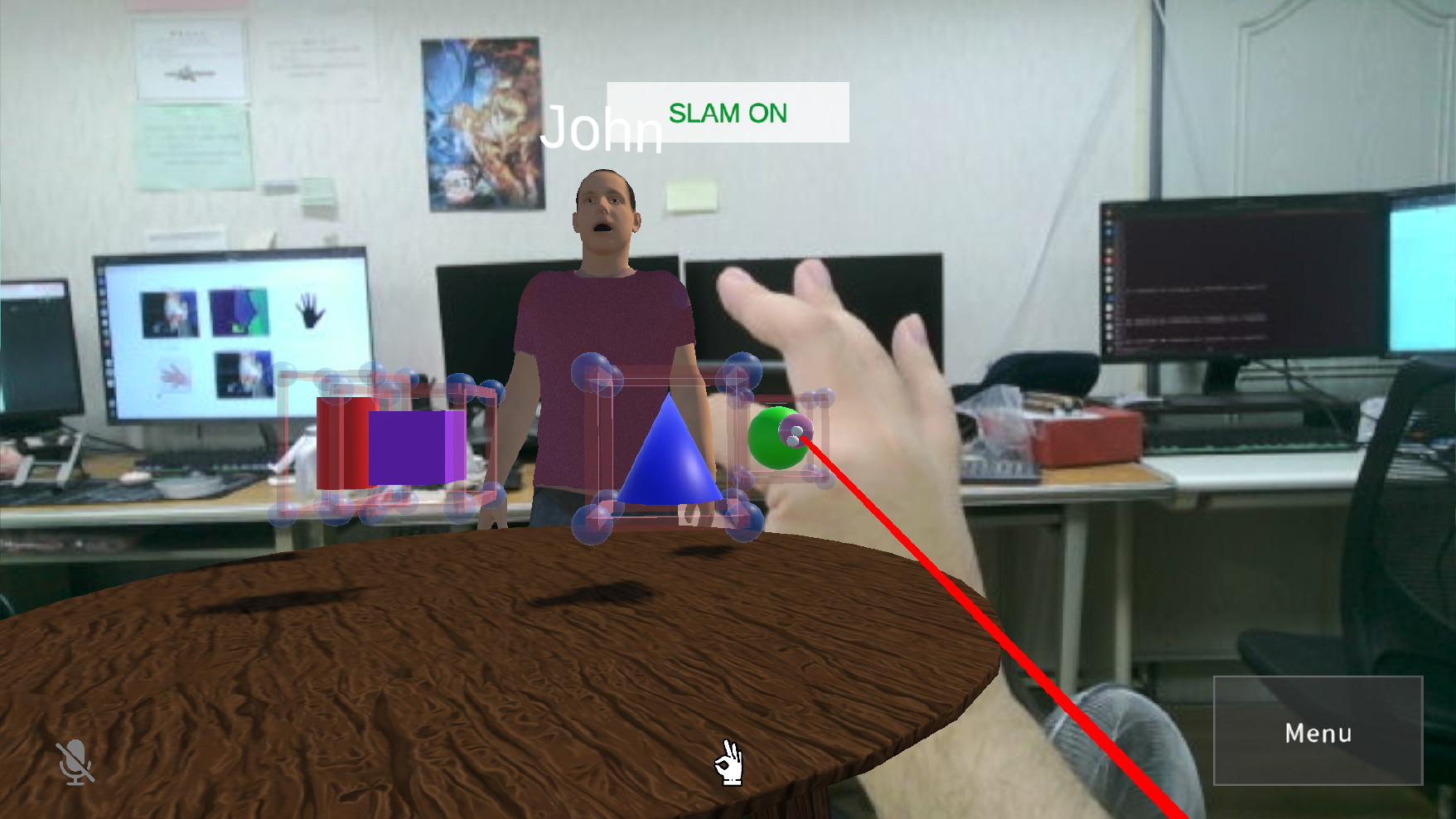} &
    \includegraphics[width=0.45\linewidth]{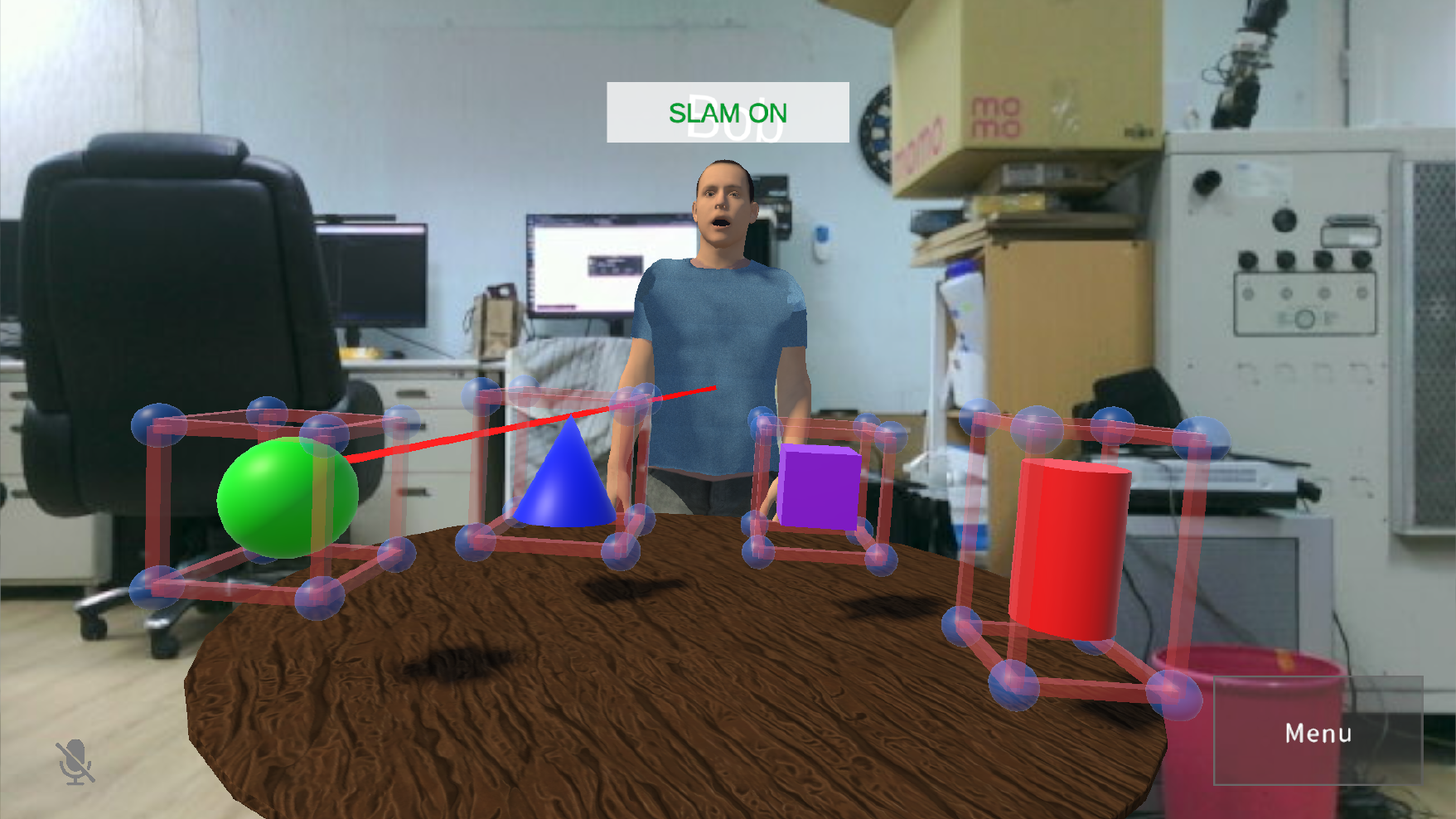} \\
    (a) & (b)
  \end{tabular}
  \caption[Laser Pointer Demonstration]{Spatial referencing via laser pointer.}
  \label{fig:laser}
\end{figure}

To support presentation scenarios, the system includes virtual auxiliary tools. \textit{Slides} can be navigated via gestures (\Cref{fig:slides}), and a \textit{Laser Pointer} allows presenters to spatially reference 3D content (\Cref{fig:laser}).

\vspace{10pt}
\noindent \textbf{Connection to Intelligent Assistant:}
Crucially, the interaction modules described above are not merely visual features; they serve as the data generation engine for the AI assistant. Every object manipulation, slide transition, and laser pointing event is serialized in real-time into a \textbf{User Event Log} containing timestamps, operator IDs, and 3D spatial coordinates. As detailed in \Cref{sec:assistant_framework}, these logs constitute the ground-truth temporal-spatial data that enables the Assistant Module to perform context-aware playback and summarization.

\subsection{Meeting Assistant Integration}\label{sec:assistant_client}
\begin{figure}[!hb]
  \centering
  \begin{tabular}{cc}
    \includegraphics[width=0.45\linewidth]{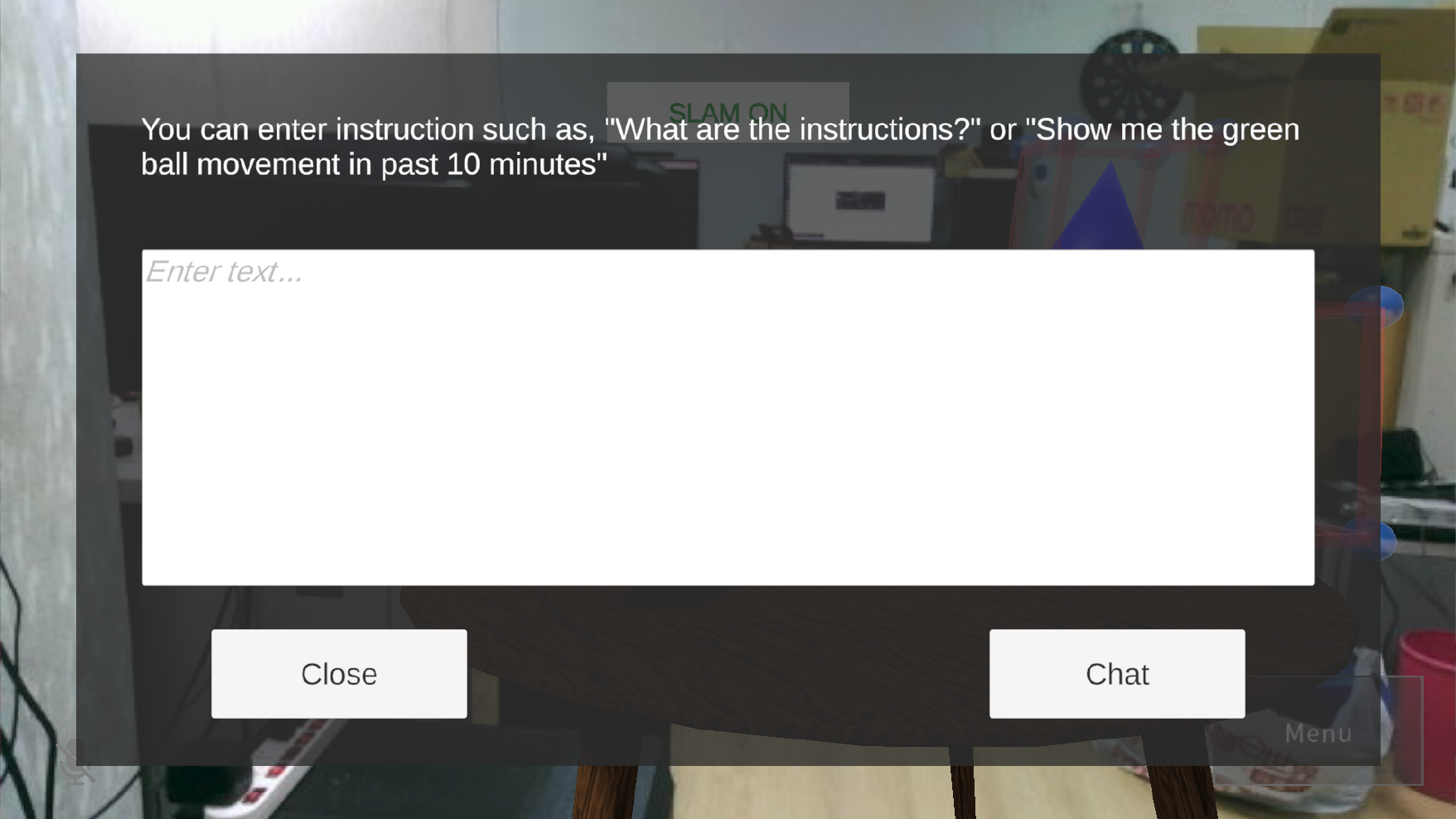} &
    \includegraphics[width=0.45\linewidth]{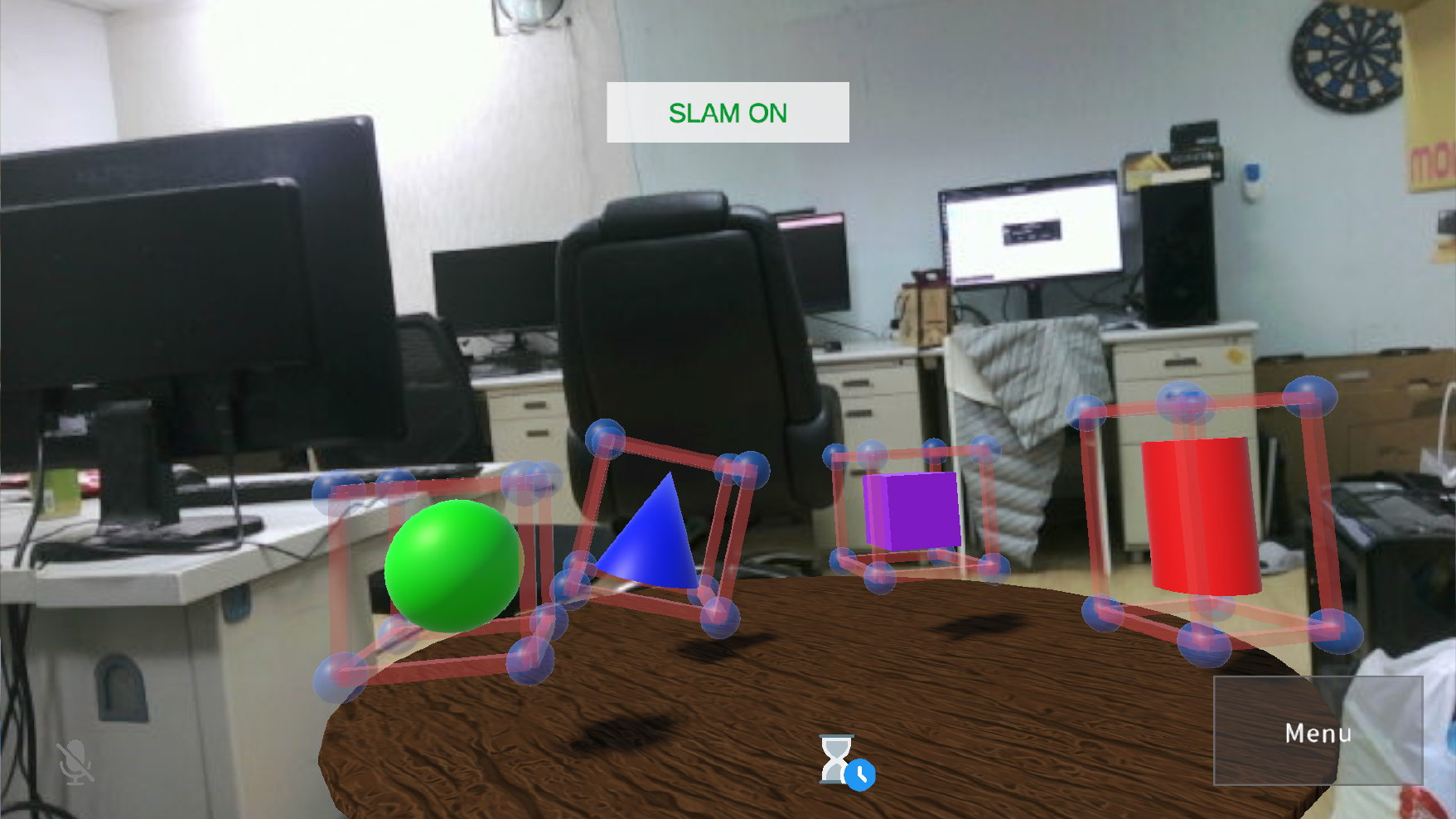} \\
    (a) & (b)
  \end{tabular}
  \caption[Instruction Panel]{(a) Instruction input panel. (b) Processing status indicator.}
  \label{fig:instruction_panel}
\end{figure}

\begin{figure}[!hb]
  \centering
  \begin{tabular}{cc}
    \includegraphics[width=0.45\linewidth]{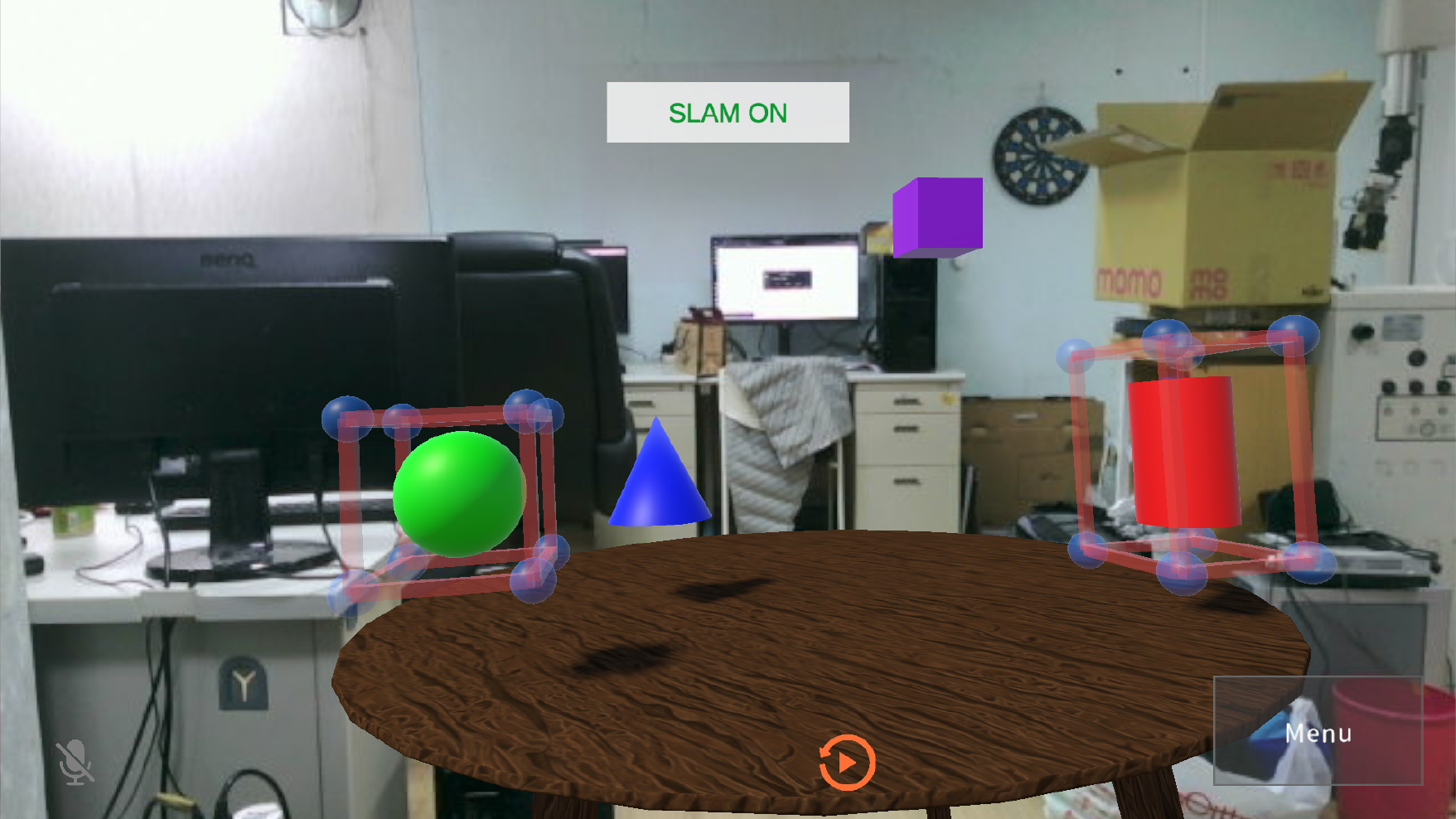} &
    \includegraphics[width=0.45\linewidth]{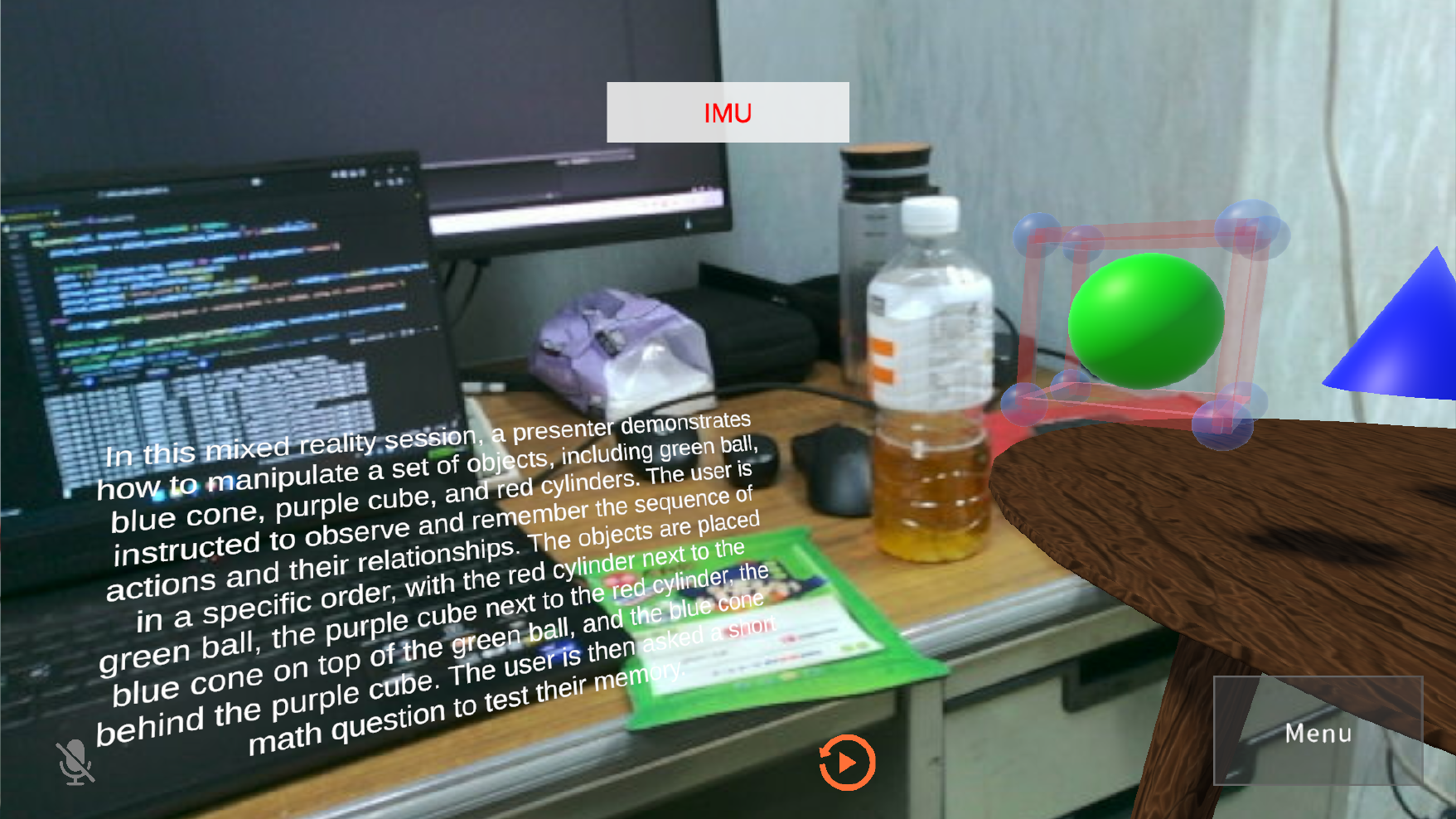} \\
    (a) & (b)
  \end{tabular}
  \caption[Playback and Summary]{(a) Scene reconstruction during playback mode. (b) Generated summary display.}
  \label{fig:playback_summary}
\end{figure}

The client-side Meeting Assistant acts as the interface for the backend AI services. It comprises an \textbf{Instruction Receiver} (\Cref{fig:instruction_panel}) for query input and a \textbf{Summary Displayer} (\Cref{fig:playback_summary}). When a user triggers a query, the client packages the query along with the local timestamp and sends it to the Assistant Server. Upon receiving the response, the client parses the returned playback logs to reconstruct the virtual scene state, effectively "replaying" the past events.

\clearpage


\section{Assistant Module}\label{sec:assistant_framework}

The Assistant is deployed on an independent server equipped with high-performance GPUs (RTX 4090) to handle compute-intensive tasks. The framework utilizes a WebSocket protocol for low-latency communication. The architecture is divided into three key pipelines: Preprocessing, Summary Generation, and Log Retrieval.

\begin{figure}[!htbp]
    \centering
    \includegraphics[width=\linewidth]{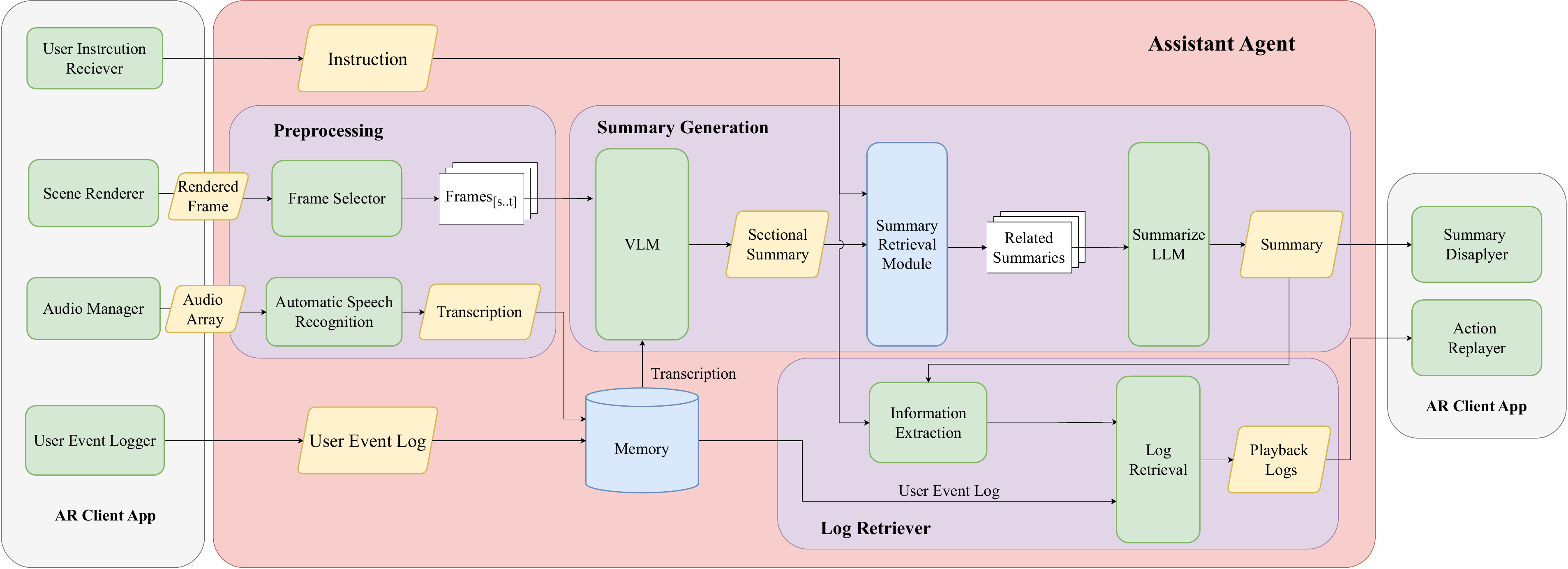}
    \caption[Framework of the Assistant Agent]{Framework of the Assistant Agent}
    \label{fig:assistant_framework}
\end{figure}

\subsection{Multi-agent Architecture}
The Assistant Server adopts a multi-agent architecture where each participant is assigned a dedicated agent instance. This design is critical for AR meetings, as each user has a unique visual perspective (First-Person View). Each agent processes the specific video feed and interaction logs of its assigned user, ensuring that summaries and playback are contextually relevant to what that specific user saw or missed. A shared memory module synchronizes global states (e.g., audio transcripts) to optimize computational efficiency.

\subsection{Preprocessing}\label{sec:preprocessing}
We employ \textbf{OpenAI Whisper}~\cite{RN107} for Automatic Speech Recognition (ASR). Whisper was selected for its robustness to accents and background noise, serving as the foundational text stream for the system. Audio is streamed in chunks, transcribed, and timestamped for alignment with visual frames.

\subsection{Summary Generation}\label{sec:summary_generation}
Summary Generation operates in two stages:
\begin{enumerate}
    \item \textbf{Sectional Summary:} The system uses a sliding window approach. Visual frames are filtered using \textbf{CLIP}~\cite{RN108} to remove redundant images (cosine similarity threshold $\tau_v$). Selected frames and aligned transcripts are processed by \textbf{LLaVA-Next}~\cite{RN109} to generate concise summaries of short meeting segments. These summaries are embedded and stored in a \textbf{FAISS}~\cite{RN117} vector database.
    \item \textbf{Instruction-Guided Summary:} Upon user query, the system utilizes \textbf{Retrieval-Augmented Generation (RAG)}. The query is embedded to retrieve the top-$k$ relevant sectional summaries, which are then synthesized by a Large Language Model (LLM) to produce the final response (\Cref{algo:sectional_summary}, \Cref{algo:instruction_guided_summary}).
\end{enumerate}

\begin{figure}[!htbp]
    \centering
    \includegraphics[width=\linewidth]{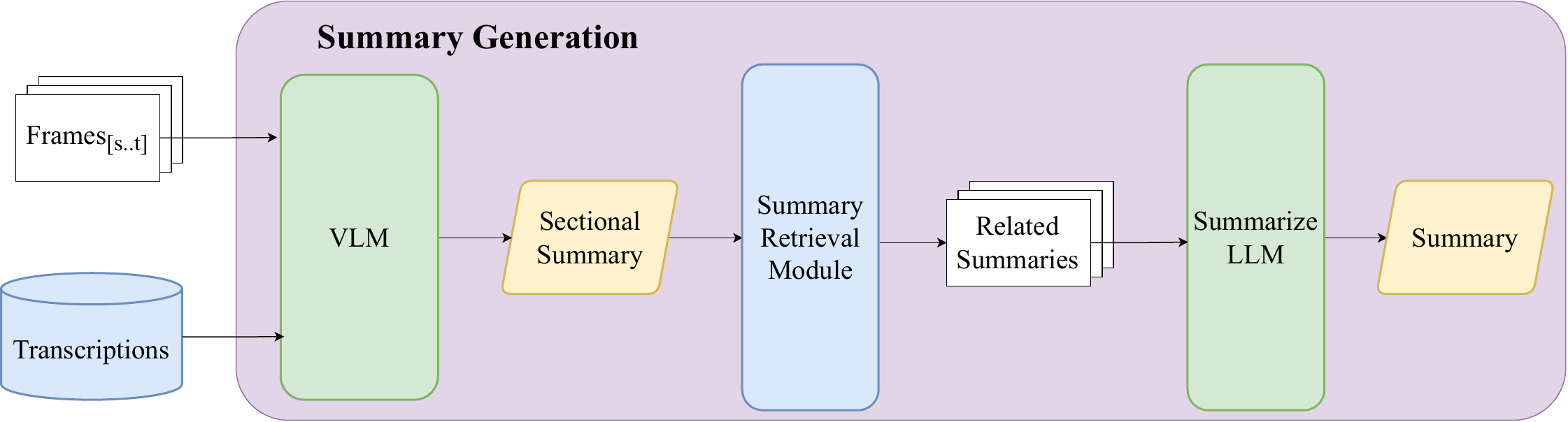}
    \caption[Overview of Summary Generation]{Overview of Summary Generation}
    \label{fig:summary_generation}
\end{figure}

\begin{algorithm}[!ht]
\caption{Sectional Summary Generation}
\label{algo:sectional_summary}
\setstretch{1.1}
\textbf{Input:} Video frame $f_t$, Context window $W$, CLIP encoder $\mathcal{E}_{CLIP}$, Video LLM $\mathcal{L}_v$\\
\textbf{Output:} Sectional Summary $S$
\begin{algorithmic}[1]
    \State $d_t \gets \operatorname{cos}(\mathcal{E}_{CLIP}(f_t), \mathcal{E}_{CLIP}(f_{t-1}))$
    \If{$d_t > \tau_v$}
        \State Append $f_t$ to context window $W$
        \If{$|W| > w_s$} \State Remove oldest frame \EndIf
        \State $S \gets \mathcal{L}_v(T_{t_0:t}, W_{t_0:t})$
        \State Save $(\vec{e}(S), S)$ into Vector Database $D_v$
        \State \Return $S$
    \EndIf
\end{algorithmic}
\end{algorithm}

\begin{algorithm}[!bth]
\caption{Instruction-Guided Summary Generation}
\label{algo:instruction_guided_summary}
\setstretch{1.15}
\textbf{Input:} Query $I$, Vector DB $D_v$, LLM $\mathcal{L}$ \\
\textbf{Output:} Summary $S_{Instr}$
\begin{algorithmic}[1]
    \State Retrieve candidates $C$ from $D_v$ using $\vec{e}(I)$
    \State $S_\text{Related} \gets \mathcal{R}(I, C)$
    \State $S_{Instr} \gets \mathcal{L}(I, S_{\text{Related}})$
    \State \Return $S_{Instr}$
\end{algorithmic}
\end{algorithm}

\subsection{Playback Log Retriever}\label{sec:log_retriever}
This module links the semantic summary to spatial actions. It queries the \textbf{User Event Logs} (generated in \Cref{sec:app}). The system extracts entities (User, Action Type, Object) from both the user's query and the generated summary using an LLM. These extracted entities are encoded into vectors to search the Event Log database for high-similarity matches (\Cref{alg:log_retriever}). This allows the system to not just "tell" the user what happened, but to "show" them by replaying the exact object manipulations.

\begin{algorithm}[ht]
\caption{Playback Log Retriever}
\label{alg:log_retriever}
\setstretch{1.15}
\textbf{Input:} Instruction $I$, Summary $S$, Log Records $\mathcal{L}$ \\
\textbf{Output:} Relevant Logs $L^{\ast}$
\begin{algorithmic}[1]
    \State $Q \gets \text{LLM\_Extract}(I) \cup \text{LLM\_Extract}(S)$
    \State Encode query elements: $\vec{e}(q)$ for all $q \in Q$
    \State $L^{\ast} \gets \emptyset$
    \For{each Log $L_j \in \mathcal{L}$}
        \If{$\cos(\vec{e}(Q), \vec{e}(L_j)) \geq \tau$}
            \State $L^{\ast} \gets L^{\ast} \cup \{L_j\}$
        \EndIf
    \EndFor
    \State \Return $L^{\ast}$
\end{algorithmic}
\end{algorithm}

\subsection{Implementation Details and Performance Analysis}\label{sec:implementation_details}

To ensure reproducibility and transparency of the system architecture, we provide the specific parameter configurations used in our implementation in \Cref{tab:implementation_parameters}.

\begin{table}[h]
    \centering
    \caption{Implementation Parameters of the Assistant Module}
    \label{tab:implementation_parameters}
    \begin{tabularx}{\textwidth}{l X}
        \toprule
        \textbf{Component} & \textbf{Configuration / Parameters} \\
        \midrule
        \textbf{ASR Model} & OpenAI Whisper (Small), Chunk duration: 30s \\
        \textbf{Video LLM} & LLaVA-Next (Video), 7B parameters \\
        \textbf{Summary LLM} & GPT-4o-mini (via API) \\
        \textbf{Embedding Model} & text-embedding-3-small (Dimensions: 1536) \\
        \textbf{Vector Database} & FAISS (FlatL2 Index) \\
        \textbf{Context Window} & Sliding Window ($w_s$): 20 frames; Text Context: 4096 tokens \\
        \textbf{RAG Settings} & Retrieval Count ($k_c$): 5; Reranking Count ($k_r$): 3 \\
        \bottomrule
    \end{tabularx}
\end{table}

\subsubsection{Theoretical Latency Analysis}
Real-time performance is critical for synchronous collaboration. While end-to-end latency depends on network conditions, we analyze the theoretical processing time ($T_{total}$) for the Assistant Module:
\begin{equation}
    T_{total} \approx T_{ASR} + T_{Trans} + T_{Ret} + T_{Gen}
\end{equation}
In our setup with an RTX 4090, the ASR processing ($T_{ASR}$) for a standard chunk averages $\sim 0.5s$. Network transmission and embedding retrieval ($T_{Trans} + T_{Ret}$) is negligible ($< 0.2s$) due to the efficient FAISS indexing. The dominant factor is LLM token generation ($T_{Gen}$), which averages $2.0s - 3.0s$ depending on summary length.

Consequently, the total latency is approximately $3.0s - 4.0s$. Since the \textbf{Playback} feature serves as an asynchronous review tool (invoked after an event has occurred), this near-real-time latency allows for fluid interaction without disrupting the ongoing meeting flow.

\subsection*{Code availability}
The implementation code is not publicly available. Details necessary to reproduce the system architecture and experimental configuration are provided in the manuscript.


\section{Server Communication}\label{sec:server}

To support the connection and interaction of multiple clients in the same virtual meeting, we have designed a system architecture with message transmission and state synchronization capabilities. The overall architecture is as follows: each client first establishes a connection with the central coordination server (Orchestrator), which is responsible for uniformly managing the connection status of all clients in the meeting and coordinating message exchange and forwarding.

Additionally, the Orchestrator also connects with various subservers to delegate the processing of different task modules. To enhance system performance and reduce communication latency, the Orchestrator can establish direct connections between clients and subservers as needed, enabling specific modules (such as audio streaming, \textit{etc}.) to interact with front-end devices with higher efficiency, thereby strengthening overall user experience and real-time interaction performance.

\subsection{Orchestrator}

\begin{figure}[!ht]
    \centering
    \includegraphics[width=0.75\linewidth]{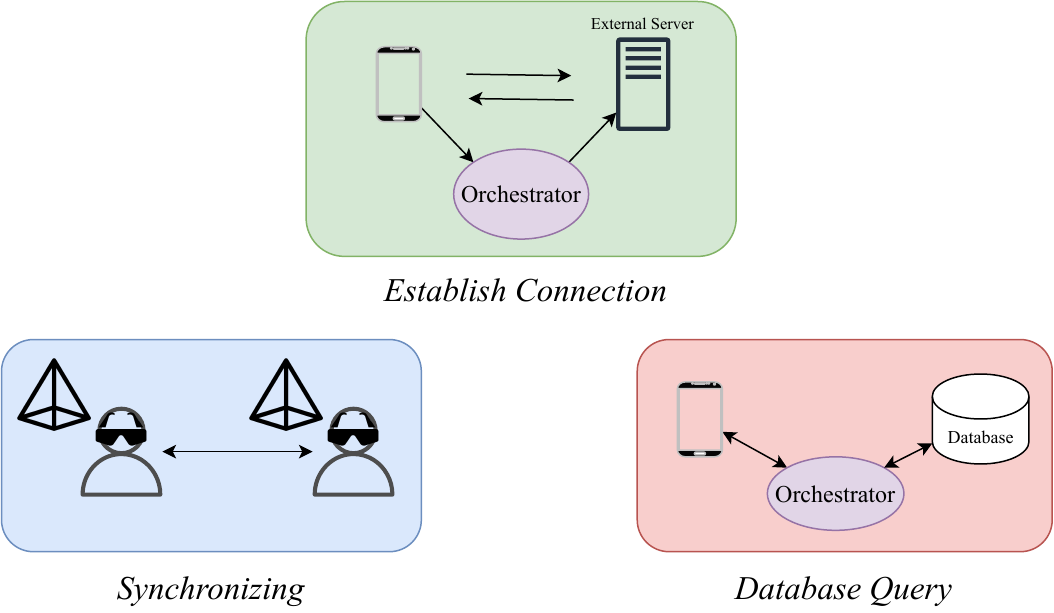}
    \caption[Orchestrator]{The tasks of orchestrator.}
    \label{fig:orchestrator}
\end{figure}

The Orchestrator (\cite{RN105},\cite{RN106}, \cite{RN38}) is responsible for connection management and data synchronization within the video conferencing system. Our implementation includes an Orchestrator that receives user IPs to establish connections and acts as a relay server. It performs the following roles as shown in \Cref{fig:orchestrator}:

\begin{itemize}
    \item Synchronizing user state information in the virtual environment, such as positions, avatar actions.
    \item Managing the connection of clients and subservers. Establish direct connections between clients and subservers if necessary.
    \item Communicate with the backend database for data retrieval and return the data to the user who requested it.
\end{itemize}

\subsection{Media Server}

\begin{figure}[!ht]
    \centering
    \includegraphics[width=0.8\linewidth]{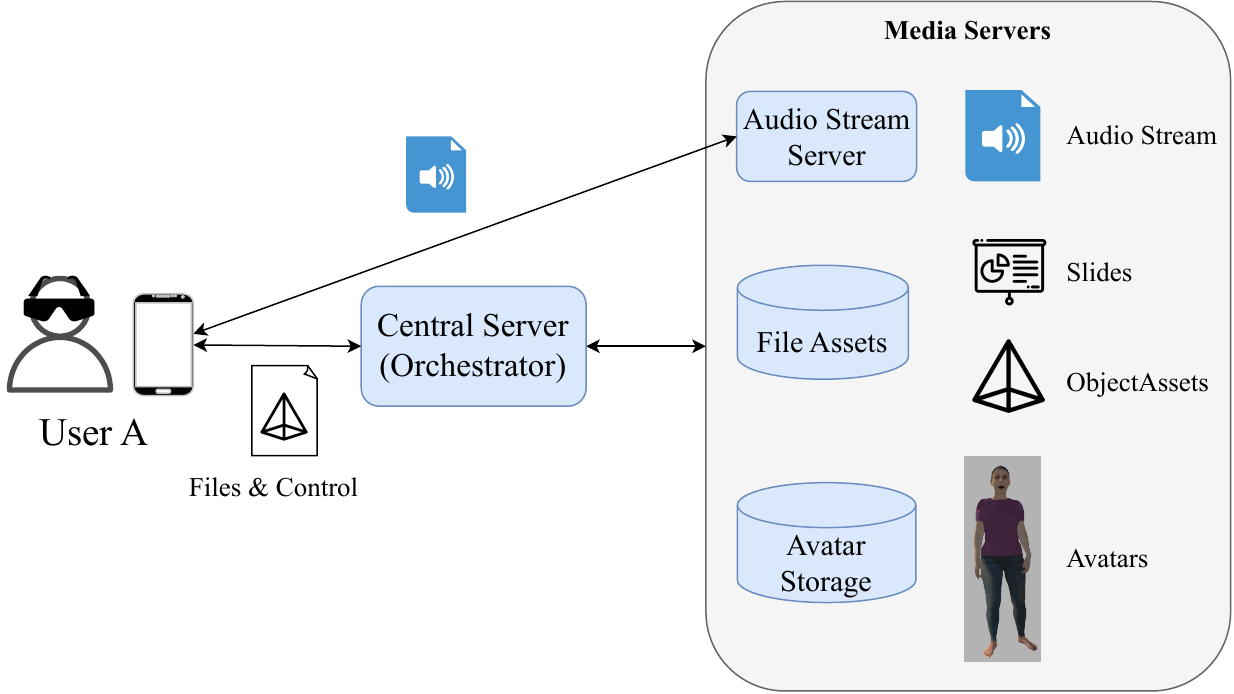}
    \caption[Media Servers]{The relation of media server and orchestrator}
    \label{fig:media_server}
\end{figure}

The Media Server handles all multimedia requirements in the meeting system, including both static resources and real-time streams. The system incorporates the following server modules as shown in \Cref{fig:media_server}:

\begin{itemize}
    \item \textbf{Avatar Storage}: Stores and manages all user avatars. Users can request specific avatars through the Orchestrator and download them from this server.
    \item \textbf{File Assets Server}: Supports file sharing within virtual meetings. It processes uploaded files (\textit{e.g.}, 3D models, PDFs, \textit{etc}) and shares them with other users via the Orchestrator. PDFs are converted to JPEGs before distribution to ensure better cross-device compatibility.
    \item \textbf{Audio Stream Server}: As real-time voice communication is essential for meetings, low-latency protocols such as Real-Time Messaging Protocol (RTMP) or WebRTC are used. Our system utilizes external server Agora~\cite{RN134} as the audio streaming server. Agora uses WebRTC protocol for streaming and has better compatibility with Unity, which is ideal for our usage.
\end{itemize}

\section{Use Case Scenarios and Generalizability}

\subsection{Primary Scenario: Remote Car Sales Presentation}
\begin{figure}[!hb]
  \centering
  \begin{tabular}{ccc}
    \includegraphics[width=0.30\linewidth]{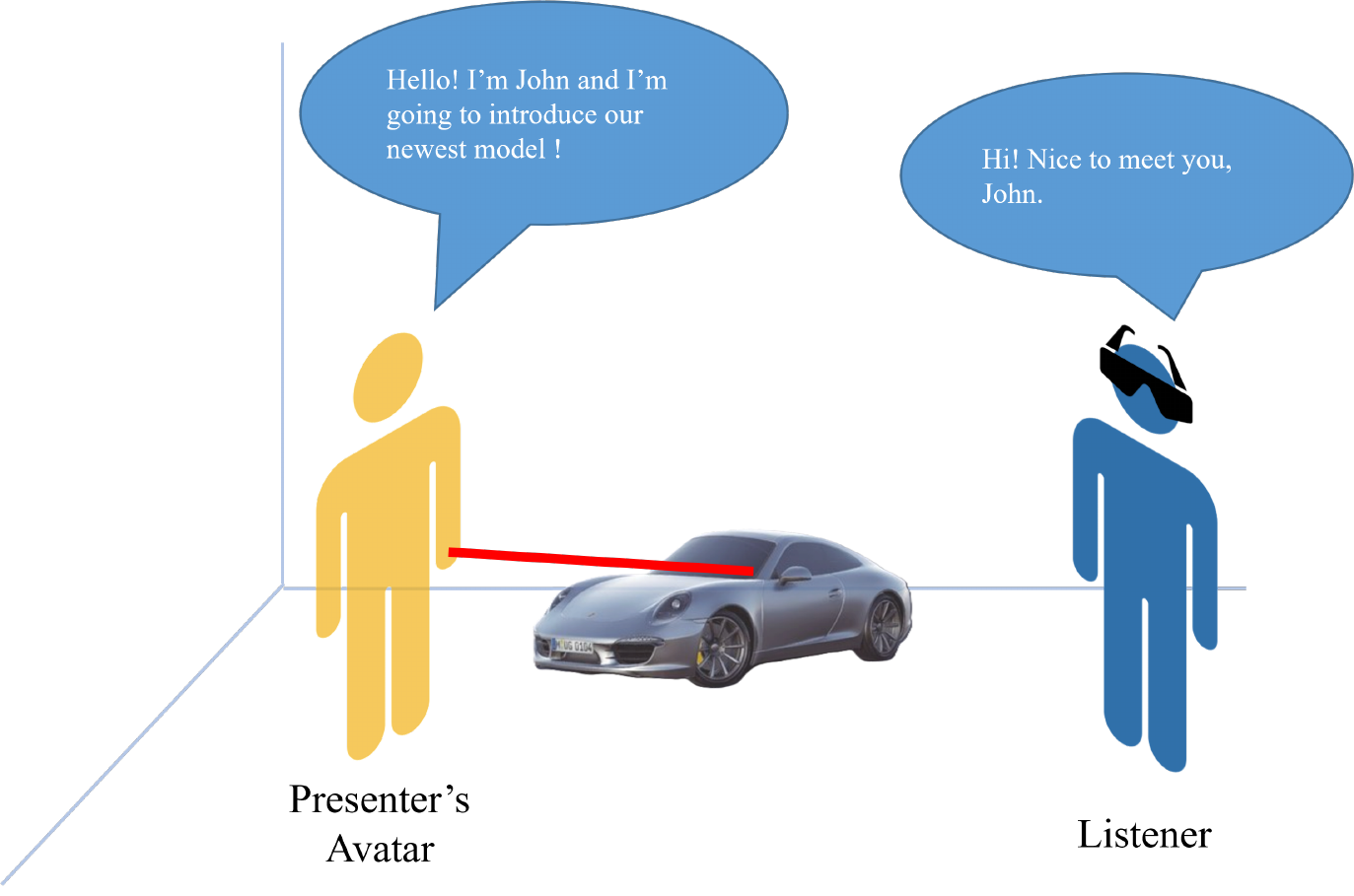} &
    \includegraphics[width=0.30\linewidth]{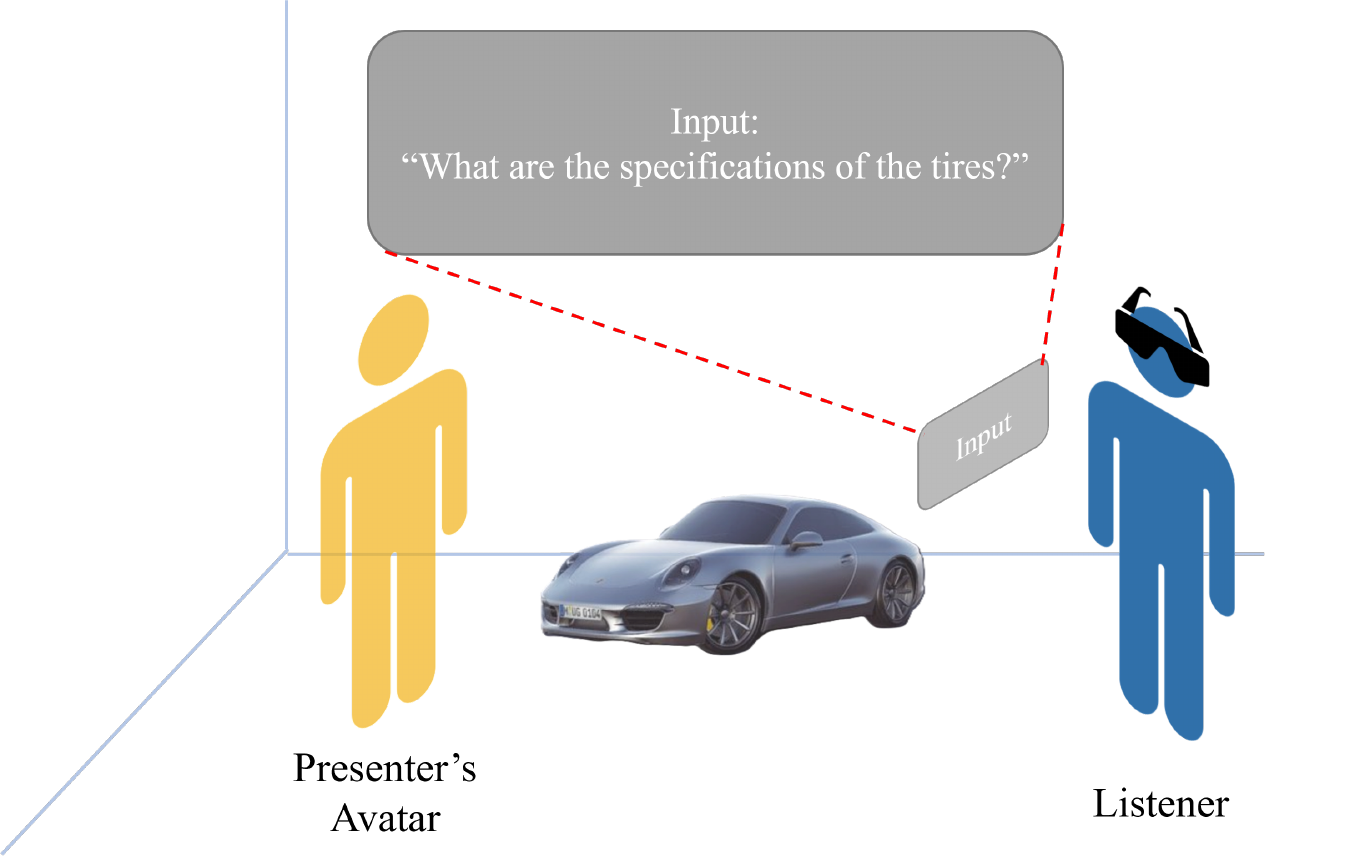} &
    \includegraphics[width=0.30\linewidth]{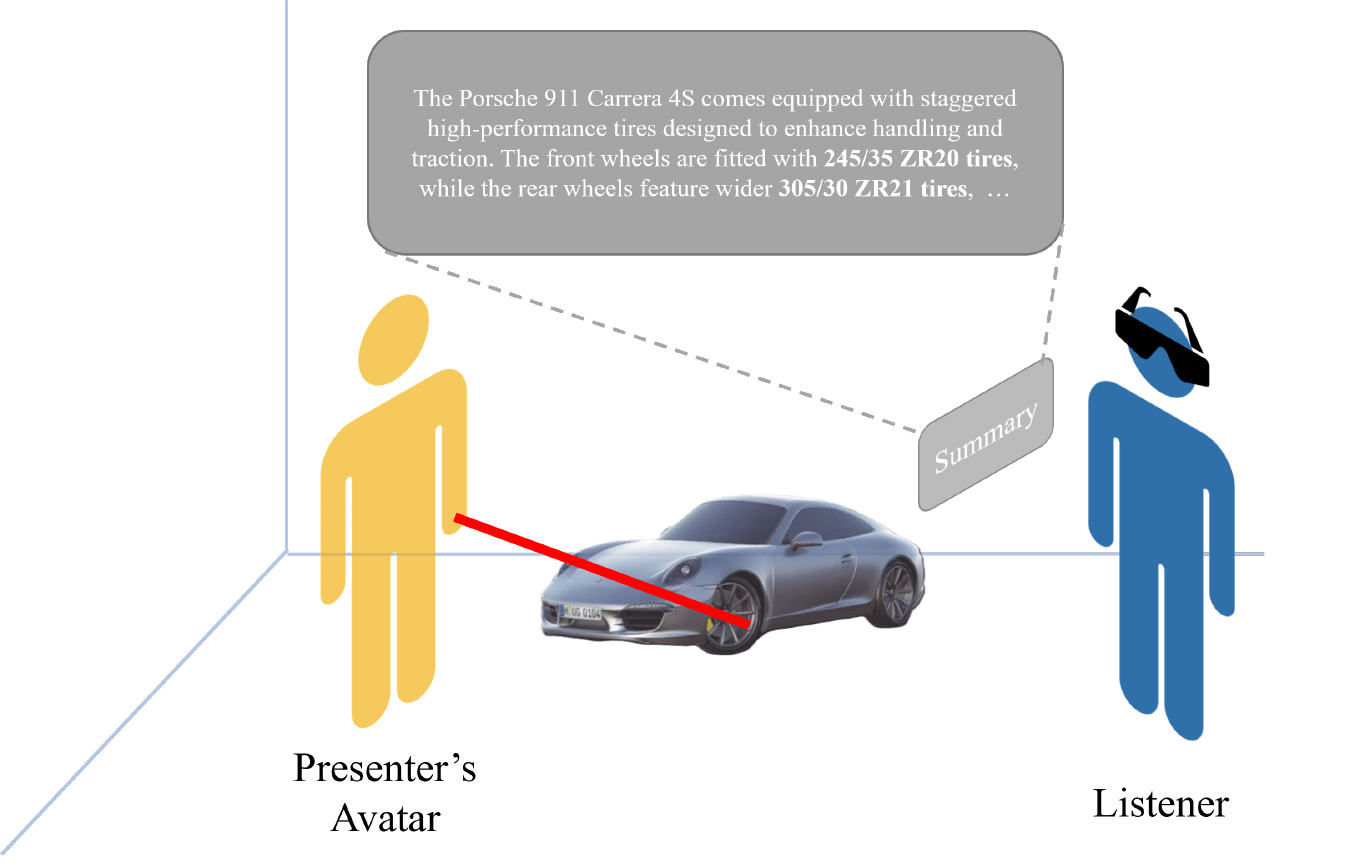} \\
    (a) & (b) & (c)
  \end{tabular}
  \caption[Use Case Illustration]{(a) Salesman introduces the car. (b) Client queries the assistant. (c) Context-aware summary and 3D spatial playback.}
  \label{fig:use_case_illustration}
\end{figure}

To illustrate the system's capabilities, we deploy ARM-RSPA in a remote sales scenario. A salesman introduces a vehicle model to a client in a shared AR space. The client, wearing AR glasses, can observe the 3D car model while the salesman highlights features using a virtual laser pointer.
When the client asks, \textit{"What are the specifications of the engine you just mentioned?"}, ARM-RSPA retrieves the relevant transcript segment using RAG and simultaneously triggers a \textbf{spatial playback}. The system re-visualizes the salesman's exact manipulation of the engine component, allowing the client to review the visual context alongside the verbal summary (See \Cref{fig:use_case_illustration}). This demonstrates the system's ability to link semantic queries with spatial history.

\subsection{Generalizability to Other Domains}
While demonstrated in sales, the ARM-RSPA architecture is generalizable to other domains requiring spatial knowledge transfer:
\begin{itemize}
    \item \textbf{Medical Training:} In remote surgical mentoring, a student could ask, \textit{"Show me the incision angle again."} The system would replay the mentor's scalpel movement trajectory without needing to restart the entire simulation.
    \item \textbf{Industrial Maintenance:} A field technician could query, \textit{"Which valve did the supervisor turn off?"} The system would highlight the specific valve and replay the rotation action, reducing errors in high-risk environments.
\end{itemize}
These scenarios highlight the versatility of the proposed "Spatial Playback" mechanism across various collaborative XR applications.

\subsection{Demonstration Result}
\begin{figure}[!htbp]
  \centering
  \includegraphics[width=\linewidth]{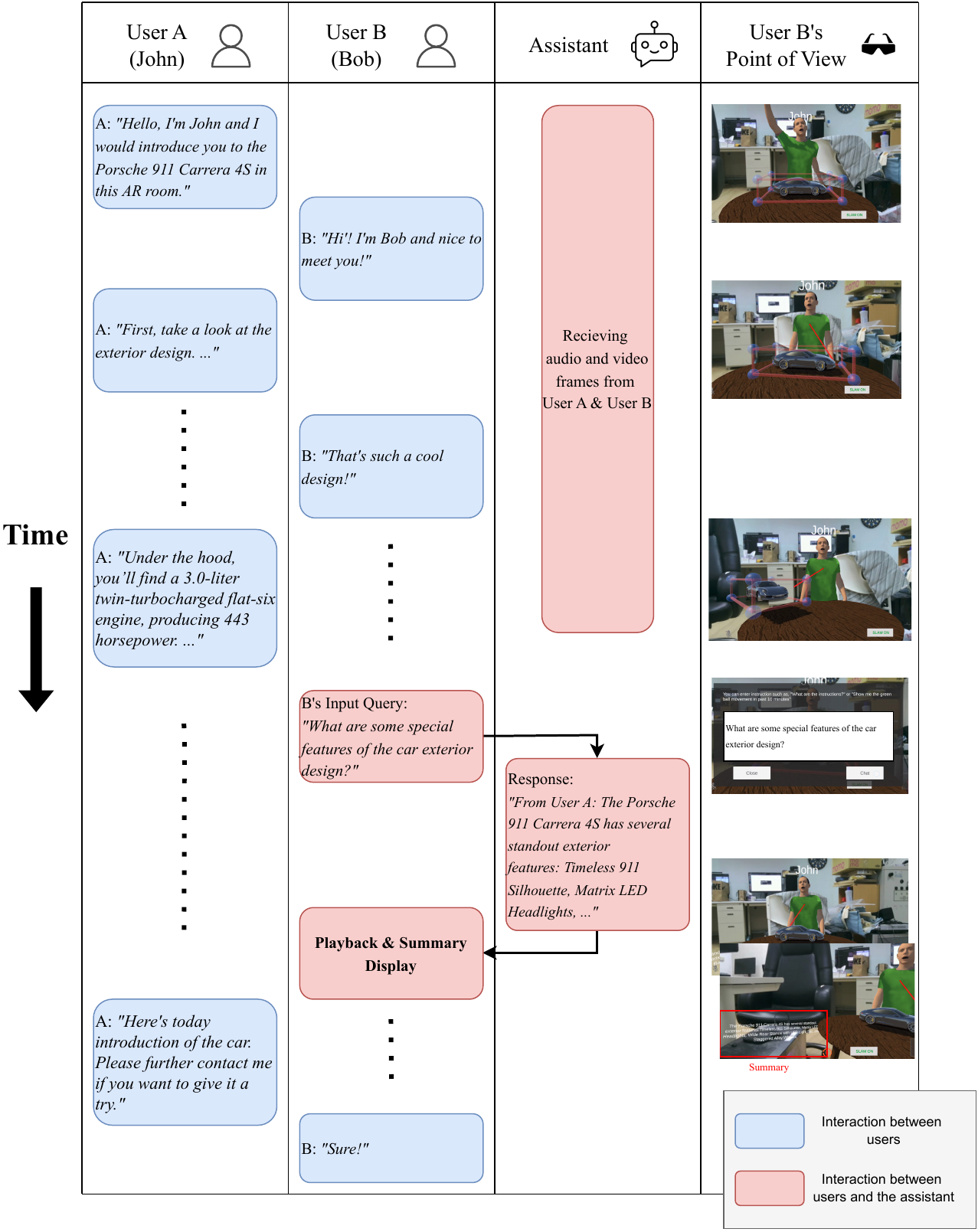}
  \caption[Use Case Sequence Diagram]{Sequence diagram of the sales scenario.}
  \label{fig:use_case_flow}
\end{figure}

\Cref{fig:use_case_flow} illustrates the sequence diagram of the demonstration. The system successfully captured the dialogue and spatial events (salesman's gestures and model rotations), processed the client's query, and executed the correct playback sequence in real-time, confirming the functional integrity of the integration pipeline.

\section{System Validation User Study}

\subsection{Design}\label{sec:exp_design}

To rigorously validate the architectural efficacy of ARM-RSPA, we designed a controlled system validation experiment. Unlike unstructured field studies, this experiment utilizes a controlled task to isolate variables and objectively measure the system's impact on \textbf{Information Recall} and \textbf{Cognitive Load}.

The overall procedure consists of three stages: Learning, Presenting, and Post-Quiz.

\subsubsection{Task Design Rationale}
The core challenge in XR meetings is the transient nature of spatial interactions. To measure the system's ability to mitigate this, we designed a task focusing on \textbf{spatial object manipulation memory}. Participants observed a presenter performing specific operations on four objects (Green Ball, Blue Cone, Purple Cube, Red Cylinder).
This simplified, controlled task was chosen over a free-form meeting to strictly control the difficulty of information and ensure that recall accuracy reflects the system's utility rather than the participant's prior knowledge or the complexity of the discussion topic.

\subsubsection{Baseline Selection Justification}
We compared ARM-RSPA against two baselines:
\begin{enumerate}
    \item \textbf{2D Video Meeting:} The current industry standard (e.g., Google Meet).
    \item \textbf{AR Meeting (AR-only):} A standard immersive environment without intelligent assistance.
\end{enumerate}
\textbf{Note on Exclusions:} We explicitly excluded text-only summarizers (e.g., standard GPT-4 output) as a baseline. Text-only summaries lack the capability to convey 3D spatial transformations (e.g., "rotated 45 degrees along the Y-axis"). Comparing a spatial playback system against a text-only tool would result in an invalid "apples-to-oranges" comparison regarding spatial understanding.

\subsection{Experimental Setup}\label{sec:exp_setup}

The setup mirrors the architecture described in \Cref{sec:component}.

\subsubsection{Server Platform}
The Central and Assistant Servers are co-located on a workstation equipped with an Intel Core i7-13700K CPU, 64GB RAM, and an NVIDIA GeForce RTX 4090 GPU (24GB VRAM) to support the LLaVA-Next and Whisper models (See \Cref{tab:server_spec}).

\begin{table}[h]
    \vspace{5pt}
    \caption{Specification of Server Machine}
    \centering
    \begin{tabularx}{\textwidth}{XX}
        \Xhline{1pt}
        \textbf{Equipment} & \textbf{Specification} \\
        \Xhline{1pt}
        Central Processing Unit (CPU) & 13th Gen Intel® Core™ i7-13700K \\
        Random Access Memory (RAM) & 64GB \\
        Graphic Processing Unit (GPU) & NVIDIA GeForce RTX 4090 \\
        Operating System (OS) & Ubuntu 22.04.5 LTS, 64bit \\
        \Xhline{1pt}
    \end{tabularx}
    \label{tab:server_spec}
\end{table}

\subsubsection{Client Platform and Device Agnosticism}
The AR application runs on a Samsung Galaxy S22 connected to \textbf{Jorjin J-Reality J7EF Plus} AR glasses (1920 $\times$ 1080 resolution, 50-degree FOV).
\textbf{Device Agnosticism:} While validated on the J-Reality headset, the proposed ARM-RSPA architecture is hardware-agnostic. The client is built on Unity using standard XR SDKs, allowing the system logic to be ported to other devices such as Microsoft HoloLens 2 or Meta Quest 3 without architectural changes.

\begin{table}[!ht]
    \vspace{5pt}
    \caption{Specification of Client Machine}
    \centering
    \begin{tabularx}{\textwidth}{XX}
        \Xhline{1pt}
        \textbf{Equipment} & \textbf{Specification} \\
        \Xhline{1pt}
        System Model & Samsung Galaxy S22 \\
        Chipsets & Qualcomm Snapdragon 8 Gen 1 \\
        RAM & 8GB \\
        OS & Android 14.0 \\
        Display & Connected to Jorjin J-Reality J7EF Plus \\
        \Xhline{1pt}
    \end{tabularx}
    \label{tab:client_spec}
\end{table}

\subsection{Participants}\label{sec:participant}

We recruited 11 participants (10 males, 1 female; age $M = 24.05, SD = 0.54$) for this within-subjects study. While the sample size is focused, the within-subjects design increases statistical power by controlling for individual variance. As shown in the Results section, the effect sizes obtained were sufficiently large to yield statistical significance, validating the robustness of the system's impact.

\subsection{Procedure}\label{sec:procedure}

Participants underwent the three conditions (2D Video, AR-only, ARM-RSPA) in a counterbalanced order to minimize learning effects.
\begin{enumerate}
    \item \textbf{Learning:} Participants familiarized themselves with the interface (skipped for Video condition).
    \item \textbf{Presenting:} Participants observed the 4 object manipulation tasks.
    \item \textbf{Distraction:} A 3-minute arithmetic task was administered to flush short-term working memory, ensuring that the Post-Quiz measured retrieval from long-term memory or system assistance.
    \item \textbf{Review (ARM-RSPA only):} Participants in the experimental group could use the Assistant to query and replay events.
    \item \textbf{Post-Quiz:} Participants answered 4 spatial recall questions (e.g., "Where was the green ball moved?").
\end{enumerate}


\subsection{Ethics declarations}

\subsubsection*{Ethics approval}
This study was approved by Research Ethics Committee E, National Taiwan University Hospital (Approval No. 202508072RIND).
All procedures were performed in accordance with the relevant guidelines and regulations and the Declaration of Helsinki.

\subsubsection*{Consent to participate}
Informed consent was obtained from all individual participants included in the study.

\subsubsection*{Consent to publish}
Written informed consent for the publication of identifiable images was obtained from all individuals appearing in the figures of this manuscript.

\section{Result and Discussion}

We analyzed the data using pairwise t-tests. Despite the focused sample size ($N=11$), the system demonstrated statistically significant improvements in key metrics, indicating a robust effect size ($r > 0.3$).

\subsection{Information Recall and Theoretical Interpretation}

\begin{figure}[!htb]
  \centering
  \begin{tabular}{cc}
    \includegraphics[width=0.4\linewidth]{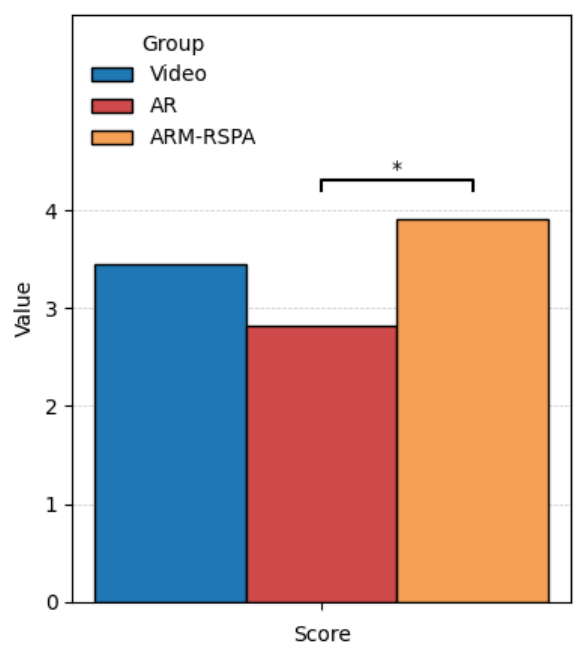} &
    \includegraphics[width=0.4\linewidth]{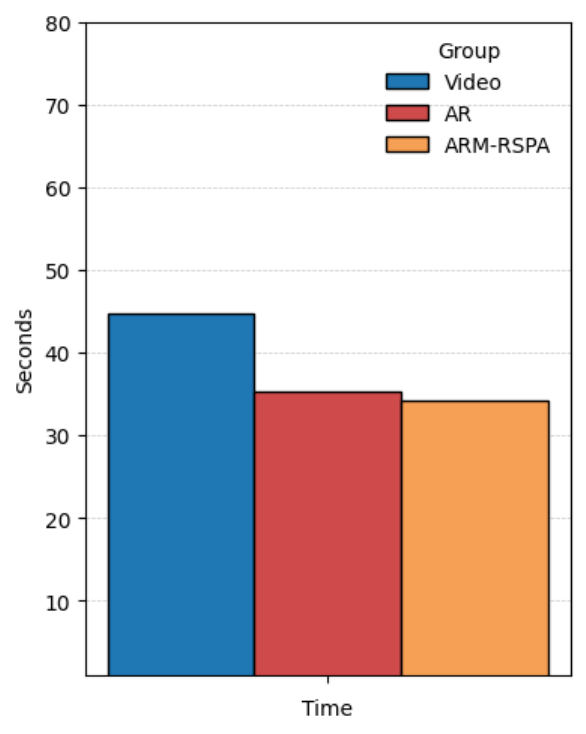}\\
  \end{tabular}
  \caption[Information Recall]{Post-quiz recall accuracy and completion time.}
  \label{fig:information_recall}
\end{figure}

Results (\Cref{fig:information_recall}) show that ARM-RSPA ($M = 3.90, SD = 0.82$) significantly outperformed the AR-only condition ($M = 2.81, SD = 1.16$) with a \textbf{statistically significant difference} ($t = -2.78, p = 0.019 < 0.05$). The \textbf{large effect size} ($r = 0.44$) confirms that the assistance provided by the system has a substantial impact on user performance.

\subsubsection{Interpretation: The Split-Attention Effect}
Notably, the Video condition ($M = 3.45$) outperformed the AR-only condition ($M = 2.81$). This counter-intuitive finding can be explained by the \textbf{Split-Attention Effect}~\cite{chandler1992cognitive}. In a standard AR meeting without assistance, the user must simultaneously process the speaker's audio, the virtual environment, and the spatial location of objects. This divides cognitive resources, leading to higher intrinsic load and lower recall.
However, ARM-RSPA ($M = 3.90$) not only recovered this loss but surpassed the Video condition. This suggests that the system's \textbf{Playback} feature successfully mitigates the split-attention penalty by allowing users to re-integrate visual and semantic information asynchronously, leveraging principles of dual coding~\cite{paivio1986mental}.

\subsection{Cognitive Load and Offloading}

\begin{figure}[!htb]
    \centering
    \includegraphics[width=\linewidth]{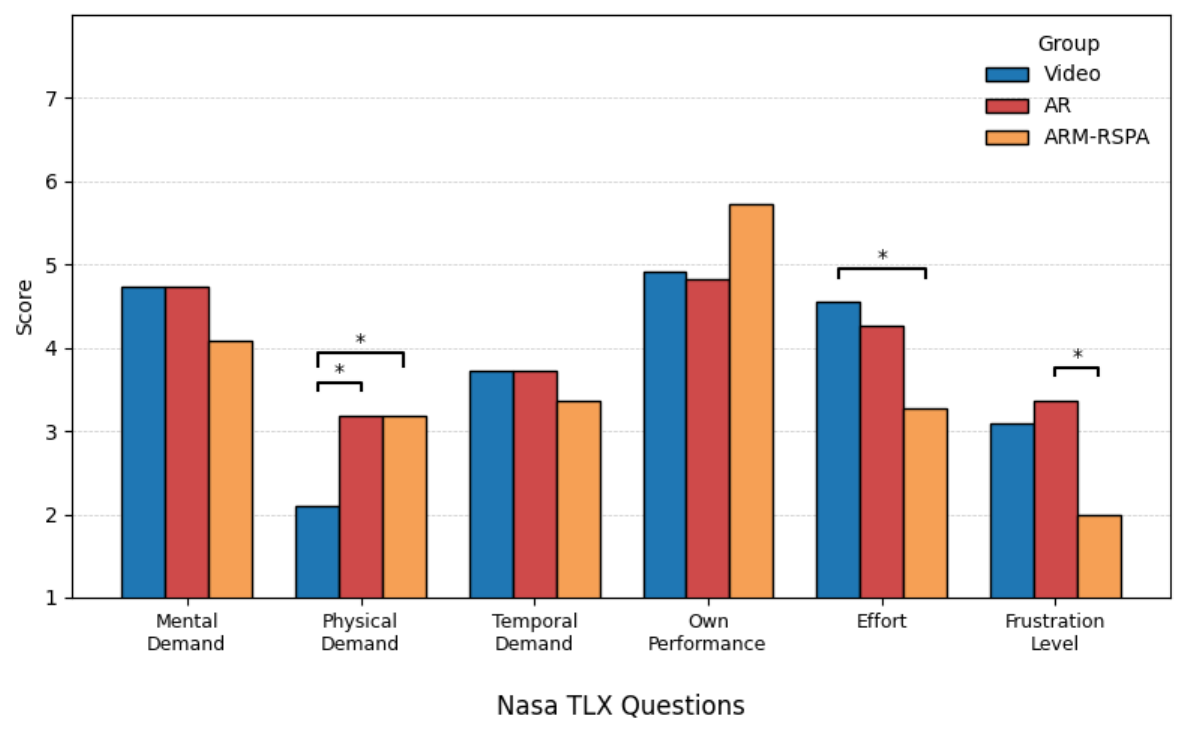}
    \caption[Cognitive Load]{NASA-TLX workload scores.}
    \label{fig:nasa_tlx}
\end{figure}

The NASA-TLX results (\Cref{fig:nasa_tlx}) provide further evidence of the system's efficacy.
We observed a significant reduction in \textbf{Frustration} for ARM-RSPA compared to AR-only ($t = 2.67, p = 0.023 < 0.05, r = 0.38$) and significantly lower \textbf{Effort} compared to Video ($t = 2.35, p = 0.04 < 0.05$).

\subsubsection{Interpretation: Cognitive Offloading}
These results align with \textbf{Cognitive Load Theory}~\cite{sweller2011cognitive}. The ARM-RSPA system acts as an \textbf{External Memory}, allowing users to "offload" the burden of holding spatial details in their working memory. Instead of fearing they might miss a detail (which increases anxiety and mental demand), users know they can retrieve it via the Assistant. This cognitive offloading capability explains the significant reduction in perceived effort and frustration.

\subsection{System Usability Evaluation}

\begin{figure}[!htb]
  \centering
  \begin{tabular}{cc}
    \includegraphics[width=0.4\linewidth]{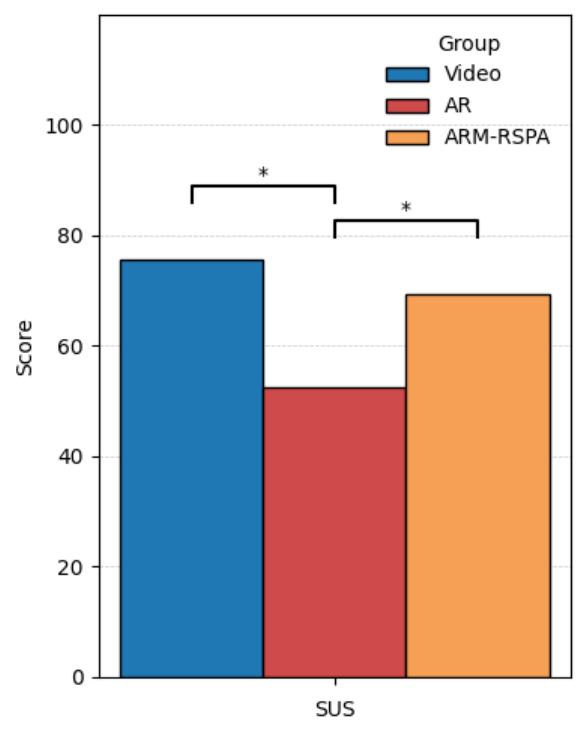} &
    \includegraphics[width=0.4\linewidth]{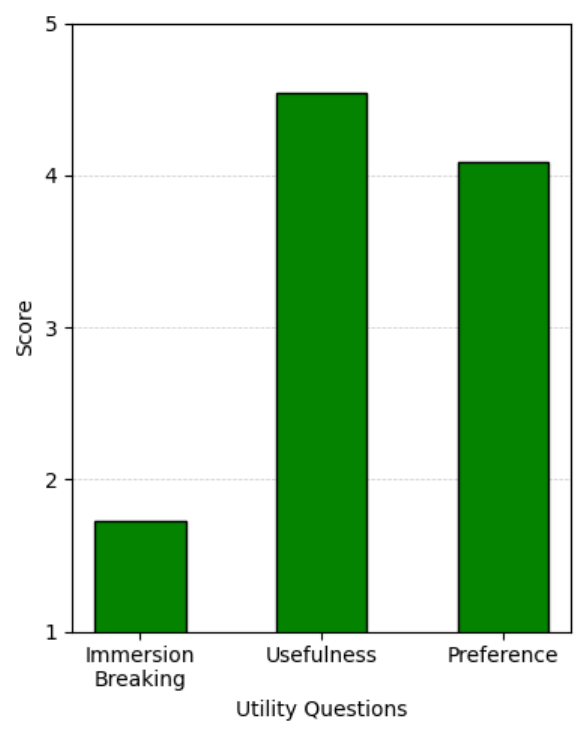}\\
  \end{tabular}
  \caption[System Usability Evaluation]{Left: SUS Scores. Right: Utility Assessment.}
  \label{fig:Usability}
\end{figure}

The System Usability Scale (SUS) scores (\Cref{fig:Usability}, Left) confirm that the added complexity of the AI assistant did not degrade usability. On the contrary, ARM-RSPA was rated significantly higher than the AR-only mode ($t = -2.27, p = 0.046 < 0.05, r = 0.33$).
Utility questions (\Cref{fig:Usability}, Right) further validate the design, with participants reporting that the system did not disrupt immersion ($M = 1.73/5$ for disruption) and strongly preferring the assistant-enabled environment ($M = 4.09/5$).


\section{Conclusion}

We presented ARM-RSPA, a system architecture that integrates large language models and vision-language models to provide intelligent assistance in synchronous AR meetings. By orchestrating Whisper, LLaVA-Next, and a custom User Event Logger, the system bridges the gap between verbal communication and spatial interaction. The core contribution is the \textbf{Application-Specific Multi-Agent Orchestration}, which enables the retrieval and spatial playback of 3D manipulation history based on natural language queries.

Our controlled system validation demonstrated that ARM-RSPA significantly outperforms standard AR meeting environments in terms of information recall and usability. Theoretical analysis suggests that the system effectively mitigates the \textbf{Split-Attention Effect}~\cite{chandler1992cognitive} inherent in AR by serving as an external memory aid, thereby reducing users' cognitive load through \textbf{Cognitive Offloading}~\cite{sweller2011cognitive}. These findings confirm the feasibility and utility of integrating generative AI agents into real-time spatial computing workflows.

\subsection{Future Work and Scalability}
To further enhance the system's robustness and scalability, future research will focus on:

\begin{itemize}
    \item \textbf{Scalable Retrieval Architecture:} Currently, the system uses a flat index for vector retrieval. To support large-scale meetings with thousands of interaction events, we plan to implement \textbf{Hierarchical Navigable Small World (HNSW)} indexing within the Vector Database to maintain low-latency retrieval.
    \item \textbf{Advanced Segmentation:} Moving beyond the current sliding window approach, we aim to integrate \textbf{Semantic Boundary Detection} to segment meeting logs based on topic shifts, improving the coherence of summaries.
    \item \textbf{Multimodal Intent Recognition:} We plan to incorporate \textbf{Gaze Tracking} and biometric data to better infer user intent, allowing the system to proactively offer assistance when it detects user confusion.
\end{itemize}

By addressing these scalability and intelligence challenges, ARM-RSPA establishes a foundation for the next generation of AI-assisted spatial collaboration tools.

\section*{Data Availability}
The aggregated data supporting the findings of this study are available from the corresponding author upon reasonable request. Raw participant-level data, including interaction logs, questionnaire responses, and any audio/video records, are not publicly available due to participant privacy and consent restrictions.

\bibliography{references}

\section*{Funding}
No funding was received for conducting this study.

\section*{Author contributions}
All authors contributed to the study conception and design. Material preparation, data collection, and analysis were performed by Yu-Hsiang Chen. The first draft of the manuscript was written by Yu-Hsiang Chen and Xing-You Chen. Hsing-Yuan Wang, Ting-Hao Chiu, and Robin Fischer contributed to revising the manuscript and to the organization and analysis of the experimental data and results. Li-Chen Fu supervised the project and reviewed the manuscript. All authors read and approved the final manuscript.

\section*{Additional Information}

\subsection*{Competing interests}
The authors have no relevant financial or non-financial interests to disclose.

\end{document}